\documentclass[aps,prl,reprint,floatfix,superscriptaddress,nofootinbib,amsmath,amssymb]{revtex4-2}
\usepackage[T1]{fontenc}
\usepackage{lmodern,microtype,tikz,booktabs}
\usetikzlibrary{arrows.meta,decorations.pathmorphing,decorations.pathreplacing}
\usepackage[colorlinks=true,allcolors=teal!55!black]{hyperref}
\newcommand{\Li}{\operatorname{Li}}
\newcommand{\Trp}{\mathcal T_{123}}
\newcommand{\eps}{\epsilon}
\newcommand{\cyc}{\mathrm{cyc}}
\newcommand{\ord}{\mathcal O}
\newcommand{\cusp}{\mathrm{cusp}}

\definecolor{sea}{HTML}{006D78}
\definecolor{gold}{HTML}{CC6728}
\definecolor{ink}{HTML}{24374D}
\tikzset{susyray/.style={draw=ink,line width=.45pt,double=white,double distance=.8pt}}
\newcommand{\dd}{\mathrm d}

\newcommand{\T}{\mathcal T}

\newcommand{\mcal}{\mathcal M}
\newcommand{\xcal}{\mathcal X}
\newcommand{\dcal}{\mathcal D}

\usetikzlibrary{calc,decorations.markings}
\begin{document}
\title{Three-Loop Tripole Correlations of Supersymmetric Wilson Lines}
\author{Cong-Hao Qin}
\email{qinconghao@sjtu.edu.cn}
\affiliation{School of Physics and Astronomy, Shanghai Jiao Tong University, Shanghai 200240, China}
\author{Tianya Xia}
\email{xiatianya@sjtu.edu.cn}
\affiliation{School of Physics and Astronomy, Shanghai Jiao Tong University, Shanghai 200240, China}
\author{Kai Yan}
\email{yan.kai@sjtu.edu.cn}
\affiliation{School of Physics and Astronomy, Shanghai Jiao Tong University, Shanghai 200240, China}
\affiliation{Key Laboratory for Particle Astrophysics and Cosmology (MOE), Shanghai 200240, China}
\author{Li Lin Yang}
\email{yanglilin@zju.edu.cn}
\affiliation{Zhejiang Institute of Modern Physics, School of Physics, Zhejiang University, Hangzhou 310027, China}

\begin{abstract}
We compute the three-loop anomalous dimensions correlating three locally supersymmetric Wilson lines in $\mathcal{N}=4$ super Yang--Mills theory at arbitrary generalized cusp angles. For the two independent tripole functions, we construct compact $d\log$ integrands from four master diagrams and their pinches, exploiting remarkable cancellations among the contributing three-loop webs. The final results are expressed in pure weight-five generalized polylogarithms, whose symbols obey restrictive adjacency and final-entry conditions. Remarkably, the antisymmetric tripole admits a factorized representation in terms of single-cusp functions at generic angles. Our results provide central ingredients for the three-loop soft anomalous dimension of scattering amplitudes with massive partons~\cite{partII}.
\end{abstract}
\maketitle
\raggedbottom
\suppressfloats[t]

% Slightly tighten only the introduction to accommodate its new footnote.
\begingroup
\linespread{0.96}\selectfont
\section{Introduction}

The soft singularities of scattering amplitudes in QCD~\cite{Catani,STY} and $\mathcal N=4$ super Yang--Mills (SYM) theory~\cite{ABDK,BDS} are governed by anomalous dimensions of correlators of semi-infinite Wilson lines along the external momenta~\cite{KR1987,KR,BNmassless,GM}. Non-Abelian exponentiation organizes the logarithm of a Wilson-line correlator into webs with connected color factors~\cite{GLSW,GSW}. For massless scattering, the dipole formula receives its first kinematically nontrivial correction from four-line correlations at three loops~\cite{ADG,boot}. At four loops, high-energy and collinear limits constrain multiparton correlations~\cite{BNfour,ReggeFour,MultiCollinear}.

When at least two partons are massive, three-line
correlations arise already at two loops~\cite{BN,Mitov2009,Ferroglia,FerrogliaFull,Mitov2010}.
At this order they are sums of products of single-cusp
functions. Three-loop results with one massive
parton~\cite{LS,GZ} leave open whether this simplicity
survives for three independent cusp angles.
At generic kinematics, the large number of diagrams
and the emergence of elliptic sectors~\cite{MilloyThesis}
in the underlying Feynman integrals pose challenges
for a direct computation with three massive partons.

% Insert \input{two_loop_YT.tex} after the paragraph on the two-loop
% tripole in Section I. Use \suppressfloats[t] after \maketitle to reserve
% the first column for the introduction. Requires graphicx, tikz and xcolor.
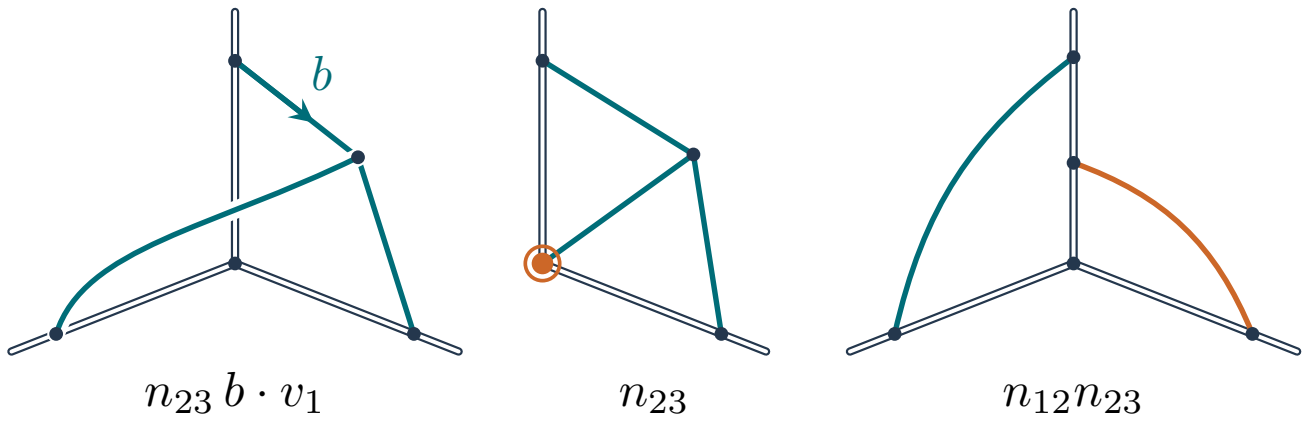
\begin{figure}[t]
  \centering
  \begingroup
  \definecolor{ytInk}{HTML}{24374D}
  \definecolor{ytSea}{HTML}{006D78}
  \definecolor{ytGold}{HTML}{CC6728}
  \resizebox{.99\columnwidth}{!}{%
    \begin{tikzpicture}[x=1cm,y=1cm,line cap=round,line join=round,
      wl/.style={draw=ytInk,line width=.45pt,double=white,double distance=.8pt},
      prop/.style={draw=ytSea,line width=1.1pt},
      numerator/.style={inner sep=0pt,anchor=base,font=\normalsize},
      dot/.style={circle,fill=ytInk,minimum size=2.8pt,inner sep=0pt}]
      % Y: one attachment on each of three Wilson lines.
      \begin{scope}
        \coordinate (O) at (0,0);
        \coordinate (A) at (-1.28,-.504);
        \coordinate (B) at (0,1.45);
        \coordinate (C) at (1.28,-.504);
        \coordinate (V) at (.88,.76);
        \draw[wl] (O)--(-1.60,-.63);
        \draw[wl] (O)--(0,1.80);
        \draw[wl] (O)--(1.60,-.63);
        % Momentum b leaves Wilson line 2 and enters the cubic vertex.
        \draw[prop] (B)--(V) coordinate[pos=.64] (btip) --(C);
        \draw[prop,-stealth] (B)--(btip);
        \node[inner sep=0pt,text=ytSea,font=\normalsize] at (.62,1.36) {$b$};
        \draw[prop,preaction={draw=white,line width=3.65pt}]
          (A)..controls (-1.08,.12) and (-.16,.25)..(V);
        \foreach \p in {A,O,B,C,V} \node[dot] at (\p) {};
        \node[numerator] at (0,-1.02) {$n_{23}\,b\cdot v_1$};
      \end{scope}
      % T: pinch the left leg of Y at the cusp. The remaining Wilson
      % lines have the orientation of the first two-line limit of S_triangle.
      \begin{scope}[xshift=2.20cm]
        \coordinate (O) at (0,0);
        \draw[wl] (O)--(0,1.80) coordinate[pos=.806] (P);
        \draw[wl] (O)--(1.60,-.63) coordinate[pos=.80] (Q);
        \coordinate (V) at (1.08,.78);
        \draw[prop] (P)--(V)--(Q);
        \draw[prop] (O)--(V);
        \foreach \p in {P,Q,V} \node[dot] at (\p) {};
        \fill[ytGold] (O) circle (2.2pt);
        \draw[ytGold,line width=.75pt] (O) circle (3.5pt);
        \node[numerator] at (.80,-1.02) {$n_{23}$};
      \end{scope}
      % Double ladder. Lines 1, 2, 3 run left, up and right.
      % On line 2 the 12 insertion is farther from the cusp than the 23 insertion.
      \begin{scope}[xshift=6.00cm]
        \coordinate (O) at (0,0);
        \draw[wl] (O)--(-1.60,-.63) coordinate[pos=.80] (I);
        \draw[wl] (O)--(0,1.80) coordinate[pos=.82] (Jout)
                                coordinate[pos=.40] (Jin);
        \draw[wl] (O)--( 1.60,-.63) coordinate[pos=.80] (K);
        \draw[prop] (I) to[bend left=20] (Jout);
        \draw[prop,draw=ytGold] (Jin) to[bend left=24] (K);
        \foreach \p in {O,I,Jout,Jin,K} \node[dot] at (\p) {};
        \node[numerator,text=black] at (0,-1.02) {$n_{12}n_{23}$};
      \end{scope}
    \end{tikzpicture}%
  }%
  \endgroup
  \caption{Two-loop master $Y$, its pinch $T$, and double ladder.}
  \label{fig:two-loop-YT}
\end{figure}

Supersymmetric theories offer a promising starting point
to address these challenges. The two-line cusp provides
a precedent: a coupling defined by the lightlike cusp
exposes universal angular dependence through three
loops~\cite{GHKM}, while a supersymmetric decomposition
helped determine the four-loop lightlike cusp in
QCD~\cite{HKM,VPS}.

In this work, we study the anomalous dimension of a correlator of three locally supersymmetric Wilson lines in $\mathcal N=4$ SYM. Each \mbox{Wilson line} couples to a gauge field and to a scalar of independently chosen orientation~\cite{ESZ,CHMS,HH}. The two-line generalized cusp has been studied using integrability~\cite{TBA}, radial quantization~\cite{StaticCharges} and special kinematic limits~\cite{Brem,HHsys}.

The simplification in the supersymmetric theory goes
further for the three-line correlator. Decomposed in terms of
the generalized cusp prefactors, the supersymmetric web
integrands admit four-dimensional $d\log$ representations~\cite{BernDlog,HennDlog}
for each component, consistent with the principle of maximal
transcendentality~\cite{KLOV,DixonMT}. Exploiting this property,
we uncover remarkable cancellations among Feynman diagrams
and construct compact web integrands built around just four
master diagrams with simple numerators, apart from
multiple-exchange ladders.

The simplicity of the integrands also carries over to the
differential equations (DEs). Using the single-line
infrared regularization of Ref.~\cite{HMY}, we derive DEs
directly for the master diagrams entering the anomalous
dimension. At the required orders in the dimensional
regulator, these equations close without the elliptic
contributions from the underlying Feynman integrals.

In this \emph{Letter} we present the complete three-loop tripole anomalous dimension in terms of two independent functions, $F_1$ and $F_{2,i}$, associated with distinct color structures. Both are expressed in pure weight-five generalized polylogarithms with rational angular prefactors. Remarkably, the antisymmetric tripole $F_1$ can be reconstructed from its lightlike limit, whereas $F_{2,i}$ involves genuinely three-angle functions.
The restrictive adjacency and final-entry conditions
of their symbols shed further light on recent bootstrap
approaches that target the renormalized quantity
directly~\cite{SequentialDiscontinuities,LaplacianBootstrap}.\footnote{While preparing this manuscript, we became aware of a complementary calculation~\cite{Henn2026}.}

Switching off the scalar couplings in the generalized cusp prefactors of our results reproduces the entire leading-transcendental part of the three-loop QCD tripole functions. In the companion \emph{Letter}~\cite{partII}, we establish this correspondence and obtain the complete QCD results by computing the remaining corrections.

\clearpage
\endgroup
\section{Supersymmetric tripoles at generalized cusp angles}
\label{sec:tripoles}
\label{sec:organization}
We consider three supersymmetric Wilson lines emanating from a common point, with four-velocities $v_i$ defining the trajectories $x^\mu(\tau)=\tau v_i^\mu$ and six-vectors $s_i$ specifying the scalar couplings $s_i^I\Phi_I$. Combining the gauge field and six adjoint scalars into the ten-dimensional field $\mathcal A_M=(A_\mu,\Phi_I)$ and defining $n_i=(v_i,-i s_i)$ with $v_i^2=s_i^2=1$, we write the Wilson lines~\cite{ESZ,CHMS,HH} as path-ordered exponentials
\begin{equation}
 W_i=\mathrm{P}\,e^{i g_{\rm YM}\int_0^\infty\!\dd\tau\, n_i\cdot\mathcal A},
 \qquad w=\log\langle W_1W_2W_3\rangle .
 \label{webdefinition}
\end{equation}
Each line is locally half-BPS, although the three lines need not preserve a common supercharge.

The web function $w$ is a matrix logarithm in color space. Non-Abelian exponentiation~\cite{GLSW,GSW} organizes its connected color structures by the number of Wilson lines they correlate. Its UV renormalization determines the soft anomalous dimension $\Gamma_3$ governing the correlator's scale dependence~\cite{HMY,BN}. Through three loops, its three-line contribution reads~\cite{HMY,LS}
\begin{equation}
 \Gamma_{123}=\Trp F_1+\sum_{\cyc}\T_{iijk} F_{2,i},
 \label{color}
\end{equation}
where the sum is over cyclic permutations of $(1,2,3)$ and the color tensors, with generators $T_i^a$ acting on line $i$, are
\[
 \T_{ijk}=i f^{abc}T_i^a T_j^b T_k^c,\qquad
 \T_{iijk}=f^{ade}f^{bce}T_i^{\{a}T_i^{b\}}T_j^c T_k^d .
\]
The antisymmetric tripole $F_1$ starts at two loops, while $F_{2,i}$ first appear at three loops, with three choices of $i$ in open color space owing to the $j\leftrightarrow k$ symmetry of the color tensor.

At fixed $v_i$, the scalar orientations enter only through numerator contractions $n_{ij}=n_i\cdot n_j$ (Fig.~\ref{fig:two-loop-YT}). In the bent-contour convention, the cusp and scalar angles obey $\cos\phi_{ij}=-v_i\cdot v_j$ and $\cos\theta_{ij}=-s_i\cdot s_j=-s_{ij}$. With $x_{ij}=e^{i\phi_{ij}}$, we introduce the generalized-cusp prefactor~\cite{CHMS,HH,GHKM}
\begin{equation}
 \xi_{ij}=\frac{\cos\theta_{ij}-\cos\phi_{ij}}{i\sin\phi_{ij}}
         =\frac{2x_{ij}}{x_{ij}^2-1}\,n_i\cdot n_j.
 \label{kin}
\end{equation}
Conventional Wilson lines follow by setting $s_i=0$, so that $s_{ij}=0$ and $-\xi_{ij}$ reduces to the velocity factor $r_{ij}=(1+x_{ij}^2)/(x_{ij}^2-1)$~\cite{KR1987,HMY}.

\begin{figure}[!t]
\centering
% Color and momentum factors are suppressed.  Numerals identify Wilson lines.
% A matched pair of dashed legs contracts two ten-dimensional indices.
% The path can continue through both cubic vertices of the H diagram.
\usetikzlibrary{decorations.pathmorphing}
\begingroup
\providecolor{ink}{HTML}{24374D}
\providecolor{sea}{HTML}{006D78}
\providecolor{ochre}{HTML}{B15618}
\begin{tikzpicture}[x=1cm,y=1cm,line cap=round,line join=round,
 font=\fontsize{8.45}{9.6}\selectfont,
 every node/.style={inner sep=1pt,text=ink},
 field/.style={draw=sea,line width=.92pt},
 pairone/.style={field,dash pattern=on 2.65pt off 1.85pt},
 pairtwo/.style={draw=ochre,line width=1.04pt,dash pattern=on 1.05pt off 1.62pt},
 gluon/.style={field,decorate,decoration={snake,amplitude=1.05pt,
   segment length=4.9pt,pre length=.7pt,post length=.7pt}},
 dot/.style={circle,inner sep=0pt,minimum size=3.4pt,fill=ink},
 heading/.style={anchor=west,font=\fontsize{8.45}{10}\selectfont\bfseries},
 idx/.style={font=\fontsize{7.75}{9.0}\selectfont},
 sign/.style={font=\fontsize{10}{11}\selectfont}]
% Panel (a). The left side fixes the Wilson-line labels in each row.
\node[heading] at (0,4.69) {(a) Cubic vertex};
\draw[gluon] (4.98,4.69)--(5.68,4.69);
\node[anchor=west] at (5.76,4.69) {$A_\mu$};
\draw[pairone] (6.77,4.79)--(7.40,4.79);
\draw[pairtwo] (6.77,4.59)--(7.40,4.59);
\node[anchor=west] at (7.48,4.69) {$\mathcal A_M$};
\foreach \X/\kind in {.96/0,3.17/1,5.39/2,7.61/3}{
 \begin{scope}[shift={(\X,3.71)}]
  \coordinate (v) at (0,0);
  \coordinate (a) at (-.60,.41);
  \coordinate (b) at (.60,.41);
  \coordinate (c) at (0,-.56);
  \ifcase\kind
    \draw[field] (a)--(v)--(b) (v)--(c);
    \node[idx,left] at (a) {$1$};
    \node[idx,right] at (b) {$2$};
    \node[idx,below=1.9pt] at (c) {$3$};
  \or
    \draw[pairone] (a)--(v)--(b);
    \draw[gluon] (v)--(c);
    \node at (0,-.86) {$\xi_{12}$};
  \or
    \draw[pairone] (a)--(v)--(c);
    \draw[gluon] (v)--(b);
    \node at (0,-.86) {$\xi_{13}$};
  \or
    \draw[pairone] (b)--(v)--(c);
    \draw[gluon] (v)--(a);
    \node at (0,-.86) {$\xi_{23}$};
  \fi
  \node[dot] at (v) {};
 \end{scope}

}
\foreach \Y in {3.71}{
 \node[sign] at (2.07,\Y) {$=$};
 \foreach \X in {4.28,6.50} \node[sign] at (\X,\Y) {$+$};}
\draw[ink!28,line width=.38pt] (.01,2.57)--(8.48,2.57);
% Panel (b). At both vertices there is one gauge leg and one matched pair.
\node[heading] at (0,2.23) {(b) Joining two cubic vertices in the H diagram};
\foreach \X/\kind in {1.28/0,4.26/1,7.24/2}{
 \begin{scope}[shift={(\X,1.22)}]
  \coordinate (L) at (-.40,0);
  \coordinate (R) at (.40,0);
  \coordinate (a) at (-.94,.40);
  \coordinate (b) at (.94,.40);
  \coordinate (c) at (.94,-.40);
  \coordinate (d) at (-.94,-.40);
  \node[idx,left] at (a) {$1$};
  \node[idx,right] at (b) {$2$};
  \node[idx,right] at (c) {$3$};
  \node[idx,left] at (d) {$2$};
  \ifcase\kind
    \draw[pairone] (d)--(L)--(R)--(b);
    \draw[gluon] (a)--(L);
    \draw[gluon] (R)--(c);
    \node at (0,-.84) {$n_2^2=0$};
  \or
    \draw[pairone] (a)--(L)--(R)--(c);
    \draw[gluon] (d)--(L);
    \draw[gluon] (R)--(b);
    \node at (0,-.84) {$\xi_{13}$};
  \or
    \draw[pairone] (a)--(L)--(d);
    \draw[pairtwo] (b)--(R)--(c);
    \draw[gluon] (L)--(R);
    \node at (0,-.84) {$\xi_{12}\xi_{23}$};
  \fi
  \node[dot] at (L) {};
  \node[dot] at (R) {};
 \end{scope}}
\end{tikzpicture}
\endgroup
\caption{Angular factors from cubic vertices. Numbers label Wilson lines. Matching dashes pair indices of $\mathcal A_M$.}
\label{fig:cubicrules}

\end{figure}
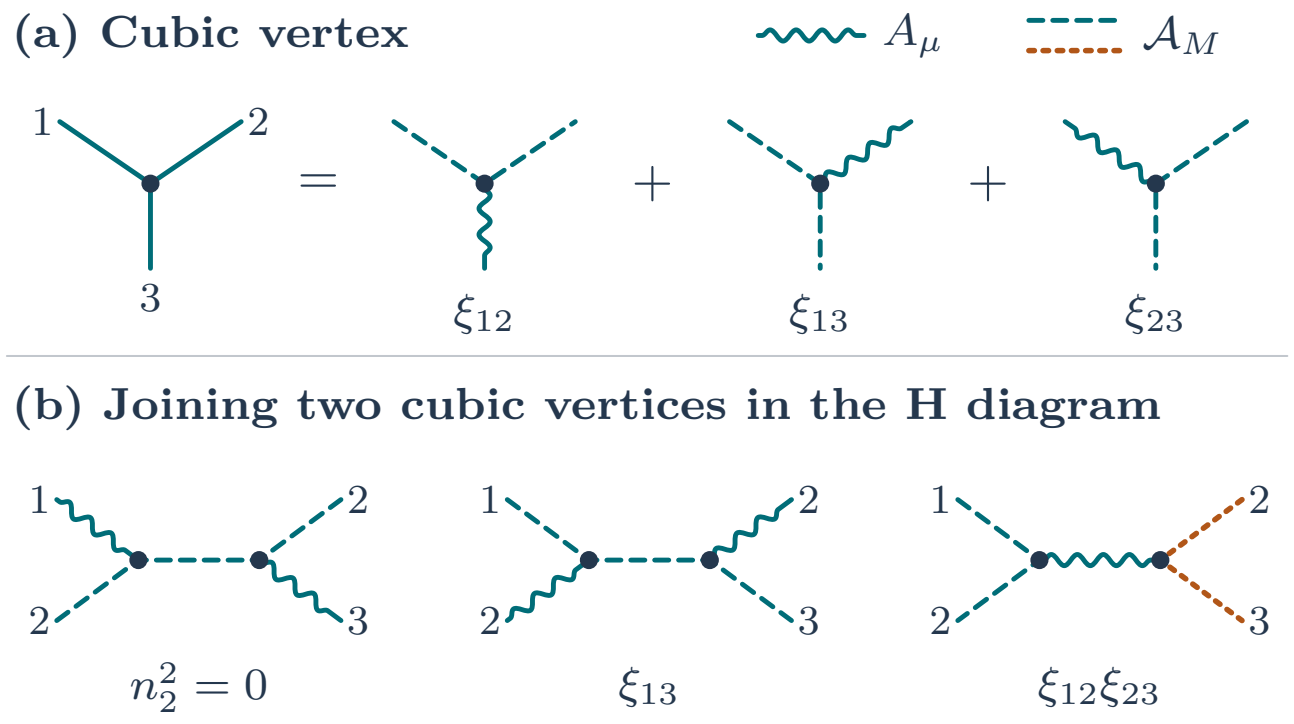

Figure~\ref{fig:cubicrules} illustrates the origin of different powers of $\xi_{ij}$: each dashed path contracts two Wilson-line couplings. The three terms of the H diagram in Fig.~\ref{fig:cubicrules}(b) yield $n_2^2=0$, $n_{13}$ and $n_{12}n_{23}$, leaving contributions proportional to $\xi_{13}$ and $\xi_{12}\xi_{23}$.

At three loops, the $\xi_{ij}$ expansion truncates at cubic order. We use dimensional reduction and expand in $a_s=g_{\rm YM}^2/(16\pi^2)$. For $SU(N_c)$, where $C_A=N_c$, the coefficients of $a_s^3$ are
\begin{equation}
\begin{aligned}
 F_1^{(3)}&=N_c\sum_{abc}\xi_{12}^{a}\xi_{23}^{b}\xi_{13}^{c}A_{abc},\\
 F_{2,2}^{(3)}&=\sum_{abc}\xi_{12}^{a}\xi_{23}^{b}\xi_{13}^{c}B_{abc},
\end{aligned}\label{main}
\end{equation}
where $a,b,c\geq0$, $1\leq a+b+c\leq3$, and the coefficients depend only on $x_{12},x_{23},x_{13}$. Cyclic relabeling gives the other $F_{2,i}$. The principle of maximal transcendentality suggests that $A_{abc}$ and $B_{abc}$ are pure weight-five functions of the cusp variables $x_{ij}$, as confirmed by our explicit calculation.

The cubic terms \textbf{210} and \textbf{111} are known~\cite{MGEW} and arise solely from three-rung ladders (families 01 and 06 in Fig.~\ref{fig:families}). We focus on the linear (\textbf{100}) and quadratic (\textbf{200}, \textbf{110}) terms, proportional to $\xi_{12}$, $\xi_{12}^2$ and $\xi_{12}\xi_{23}$, respectively, and their permutations.

\section{Simple integrand representations}
\label{sec:masterdiagrams}
\label{v39:sec:linear}
Using \textsc{Qgraf}~\cite{QGRAF}, we generate 235 three-loop
Feynman diagrams connecting all three Wilson lines, grouped
into ten topological families in Fig.~\ref{fig:families}
of the Supplemental Material.
The linear
sector \textbf{100} receives contributions from the vertex correction
(00), double attachment to a cubic vertex (09), and H diagrams
(08). The mixed sector \textbf{110} receives contributions from the
H family (08) and diagrams with an exchange accompanying
a corrected propagator (02) or a cubic vertex (02, 04, 07).
The squared sector \textbf{200} arises solely from family 07.

\emph{Master diagrams.}---We reconstruct the integrands of the
two independent tripole web functions in terms of master diagrams
with at most logarithmic singularities, leaving the Wilson lines
unregulated (see Sec.~\ref{dr:sec} for regulator-dependent corrections).
First, we restrict the allowed topologies by requiring that cuts
isolating bubble or on-shell triangle subdiagrams vanish. Adding
a rung to the two-loop masters in Fig.~\ref{fig:two-loop-YT}, following
a modified rung rule~\cite{RungRule,RungRuleCuts,FFSquared}, yields
four such topologies: $\mathcal H$, $\mathcal Y_{++}$,
$\mathcal Y_{+-}$ and $\mathcal Y_{--}$, up to permutations.

\begin{figure}[!t]
\centering
\resizebox{.98\columnwidth}{!}{% Reduced H and S components of Eqs. (8) and (9). Homogeneous numerators.
% The labels xi identify the monomials. Attach n_ij (or n_12 n_23) as in Eq. (8).
% The overall S normalization is twice that of the individual archived pinches.
% The two S limits in the seed are limits of stripped components only.
\begingroup
\begin{tikzpicture}[x=1cm,y=1cm,line cap=round,line join=round,font=\normalsize,
 ray/.style={susyray},
 edge/.style={draw=sea,line width=.9pt,-{Stealth[length=3.3pt,width=2.8pt]}},
 bridge/.style={edge,preaction={draw=white,line width=3.5pt,shorten >=12pt,shorten <=12pt}},
 dot/.style={circle,fill=ink,inner sep=0pt,minimum size=2.7pt},
 mom/.style={font=\small,text=sea,inner sep=1pt},
 every node/.style={inner sep=1.3pt}]
\newcommand{\linrays}{%
 \coordinate (O) at (0,0);
 \coordinate (L) at (-1.60,-.63);
 \coordinate (R) at (1.60,-.63);
 \draw[ray] (O)--(L) node[below]{$n_1$};
 \draw[ray] (O)--(0,1.82) node[above]{$n_2$};
 \draw[ray] (O)--(R) node[below]{$n_3$};}
\newcommand{\lincusppinch}{%
 \fill[gold] (O) circle(2.2pt);
 \draw[gold,line width=.75pt] (O) circle(3.5pt);}
% #1=1 pinches the cusp-to-r-attachment segment; s remains farther out.
\newcommand{\linParallel}[1]{%
 \linrays
 \coordinate (P) at ($(O)!.79!(L)$);
 \coordinate (Q) at ($(O)!.79!(R)$);
 \coordinate (A) at (-.93,.30);
 \coordinate (B) at (.93,.30);
 \coordinate (Ar) at (0,.68);
 \coordinate (As) at (0,1.49);
 \ifnum#1=1 \coordinate (Ar) at (O);\fi
 \draw[edge] (P)--(A);
 \draw[edge] (Ar)--(A);
 \draw[bridge] (A)--(B);
 \draw[edge] (As)--(B);
 \draw[edge] (B)--(Q);
 \foreach \name in {O,P,Q,A,B,Ar,As} \node[dot] at (\name) {};
 \node[mom] at (-1.30,.02) {$p$};
 \node[mom] at (1.30,.02) {$q$};
 \node[mom] at (.61,1.05) {$s$};
 \ifnum#1=1
  \node[mom] at (-.62,-.01) {$r$};\lincusppinch
 \else
  \node[mom] at (-.53,.65) {$r$};
 \fi}
% Single-column stack: H above S, with a thin gray separator.
\node[anchor=west,font=\normalsize\bfseries] at (0,2.65) {Top diagram $\mathcal{H}$};
\begin{scope}[shift={(1.80,0)}]\linParallel{0}\end{scope}
\node[anchor=north west] at (3.83,1.82) {$\renewcommand{\arraystretch}{1.16}
 \begin{array}{@{}l@{\ \ }r@{\ }l@{}}
 \makebox[16pt][l]{$H_{\square}$} & \xi_{12}\xi_{23}: & -2(q-p)^2\\[3pt]
 H_{\parallel}& \xi_{12}: & -4q_2p_3\\
 H_{\times}& \xi_{23}: & -4q_2q_1\\
 H_{\triangle}& \xi_{13}: & 4p_2q_2
 \end{array}$};
\draw[ink!25,line width=.45pt] (0,-1.15)--(8.35,-1.15);
\node[anchor=west,font=\normalsize\bfseries] at (0,-1.70) {Eikonal pinch $\mathcal{S}$};
\begin{scope}[shift={(1.80,-4.35)}]\linParallel{1}\end{scope}
\node[anchor=north west] at (3.83,-2.93) {$\renewcommand{\arraystretch}{1.16}
 \begin{array}{@{}l@{\ \ }r@{\ }l@{}}
 \makebox[16pt][l]{$S_{\parallel}$}& \hphantom{\xi_{23}}\xi_{12}: & 2s_3\\
 S_{\times}& \xi_{23}: & (s+q)_1\\
 S_{\triangle}& \xi_{13}: & 2q_2
 \end{array}$};
% Limits of the stripped S_triangle. The line-2 attachments in (2,2,3) are unordered.
\draw[ink!25,line width=.45pt] (0,-5.5)--(8.35,-5.5);
\node[anchor=west,font=\normalsize\bfseries] at (0,-6.05) {Two-line pinches};
\begin{scope}[shift={(1.64,-7.93)},scale=.80]
 \coordinate (O) at (0,0);
 \coordinate (P) at (0,1.48);
 \coordinate (Q) at (0,.76);
 \coordinate (X) at (-.94,.34);
 \coordinate (Y) at (.94,.34);
 \coordinate (A) at (1.264,-.4977);
 \draw[ray](O)--(0,1.87) node[right]{$n_2$};
 \draw[ray](O)--(1.60,-.63)node[right]{$n_3$};
 \draw[edge](P)--(X);\draw[edge](O)--(X);
 \draw[bridge](X)--(Y);
 \draw[edge](Q)--(Y);\draw[edge](Y)--(A);
 \foreach \name in {X,Y,P,Q,A} \node[dot] at (\name) {};
 \lincusppinch
\end{scope}
\begin{scope}[shift={(6.30,-8.06)},scale=.82]
 \coordinate (O) at (0,0);
 % Homogeneous cancellation of -q'_3 pins q' to O. The s' end stays on line 3.
 \coordinate (P) at (-1.264,-.4977);
 \coordinate (Q) at (1.264,-.4977);
 \coordinate (X) at (-.94,1.29);
 \coordinate (Y) at (.94,1.29);
 \draw[ray](O)--(-1.60,-.63)node[left]{$n_1$};
 \draw[ray](O)--(1.60,-.63)node[right]{$n_3$};
 \draw[edge](P)--(X);\draw[edge](O)--(X);\draw[edge](X)--(Y);
 \draw[edge](Q)--(Y);\draw[edge](Y)--(O);
 \foreach \name in {X,Y,P,Q} \node[dot] at (\name) {};
 \lincusppinch
\end{scope}
\node at (1.93,-9.05) {$S_\triangle(2,2,3)$};
\node at (6.30,-9.05) {$S_\triangle(1,3,3)$};
\end{tikzpicture}
\endgroup}
\caption{The H diagram, its pinch $\mathcal S$ and the two-line limits of $S_\triangle$. Orange circles mark insertions at the cusp.}
\label{v39:fig:linearrep}
\end{figure}
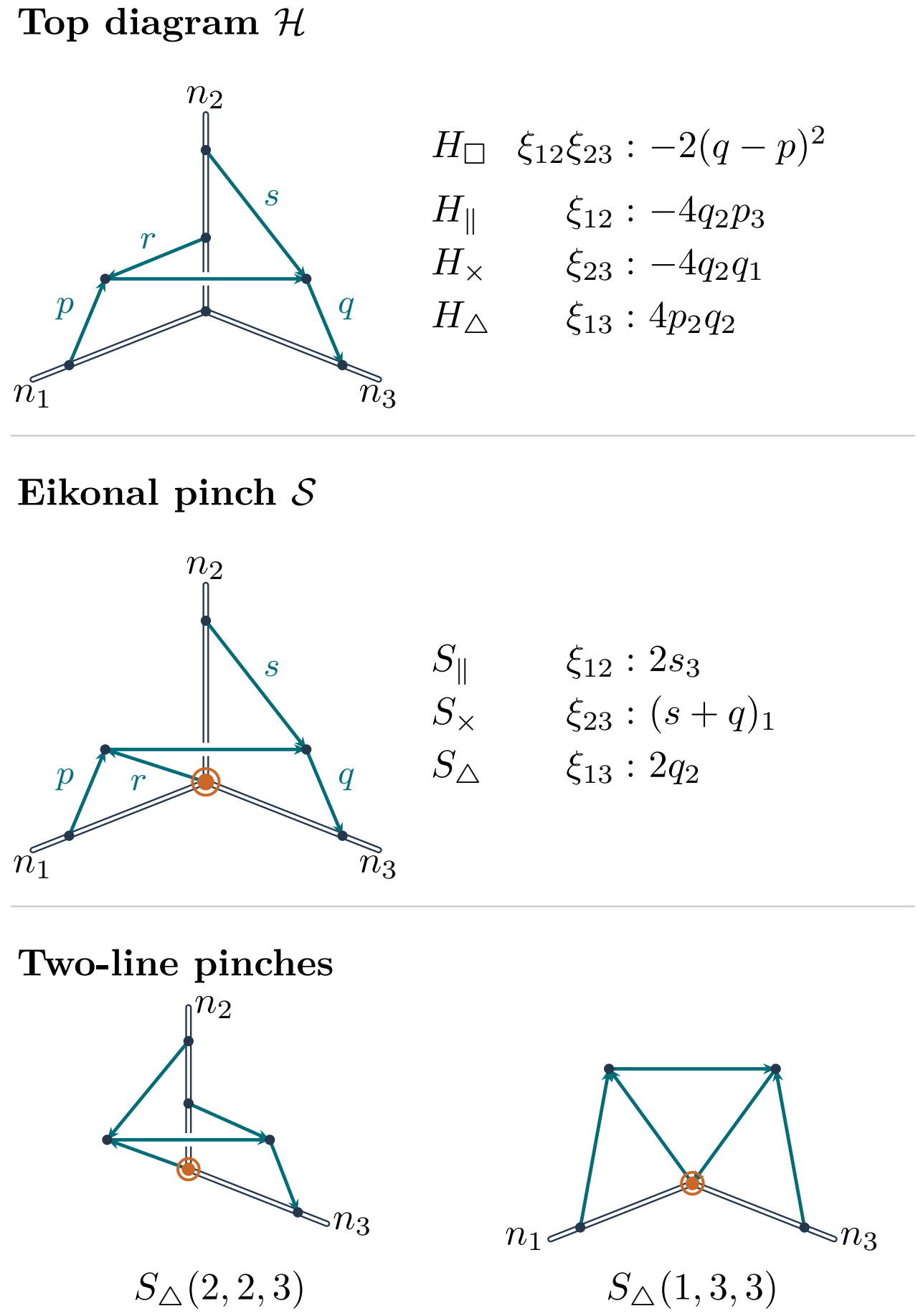

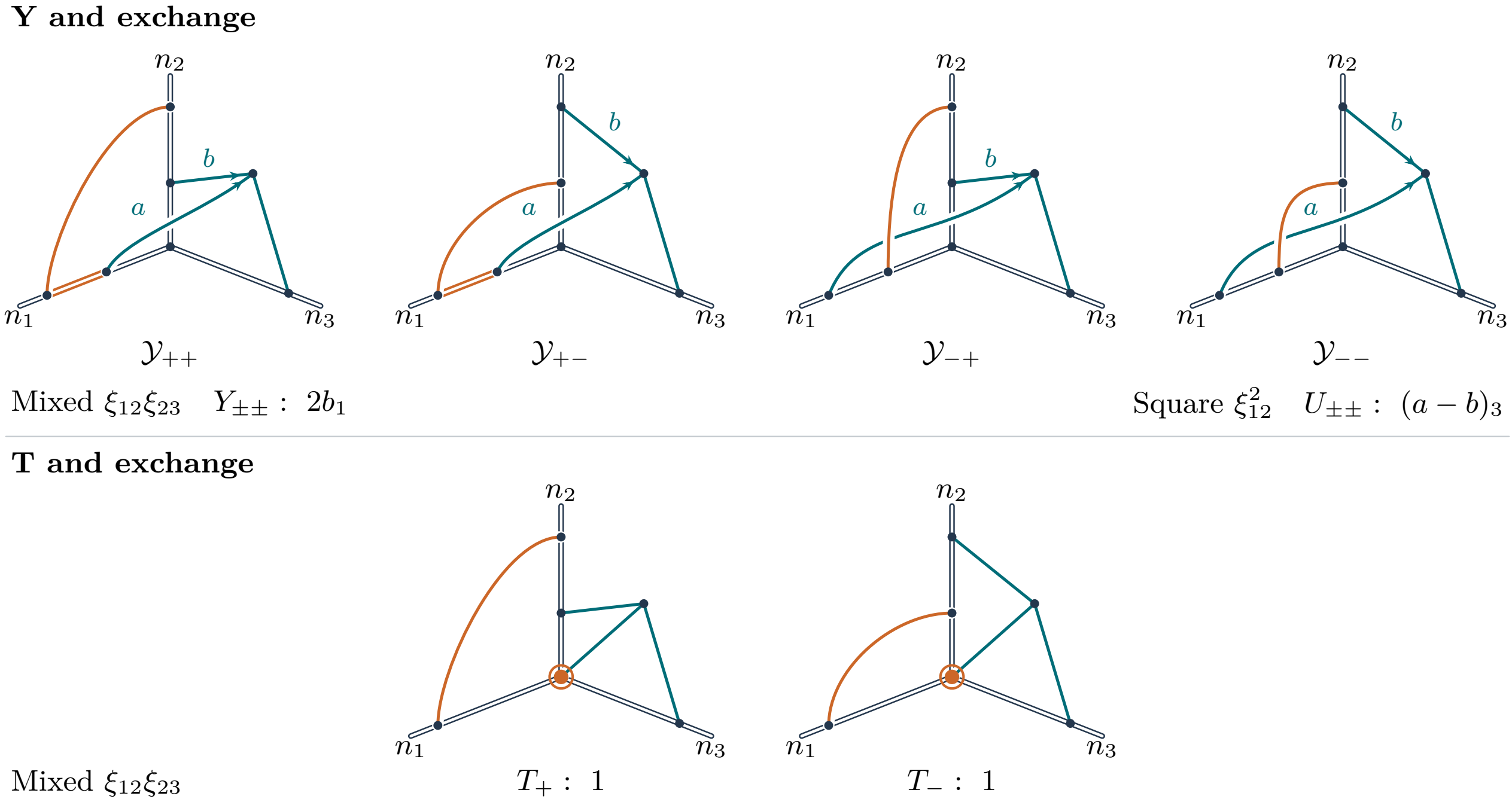
\begin{figure*}[t]
\centering
\resizebox{.94\textwidth}{!}{% Topologies and routing copied from the final combined simple-integrand note.
\begingroup
\begin{tikzpicture}[x=1cm,y=1cm,line cap=round,line join=round,font=\small,
 ray/.style={susyray},
 wav/.style={draw=sea,line width=.9pt},
 momentum/.style={postaction={decorate},decoration={markings,mark=at position -3.75pt with {\arrow[sea]{Stealth[length=3.3pt,width=2.8pt]}}}},
 exchange/.style={wav,draw=gold},
 under/.style={preaction={draw=white,line width=3.5pt}},
 dot/.style={circle,fill=ink,inner sep=0pt,minimum size=2.7pt},
 mom/.style={font=\footnotesize,text=sea,inner sep=1pt},
 every node/.style={inner sep=1.3pt}]
\newcommand{\qRays}{%
 \coordinate (O) at (0,0);\coordinate (L) at (-1.60,-.63);\coordinate (R) at (1.60,-.63);\coordinate (P) at (1.26,-.495);
 \draw[ray] (O)--(L) node[below]{$n_1$};\draw[ray] (O)--(0,1.82) node[above]{$n_2$};\draw[ray] (O)--(R) node[below]{$n_3$};}
\newcommand{\qY}[3]{%
 \qRays
 \ifnum#1=1 \coordinate (X) at ($(O)!.82!(L)$);\coordinate (A) at ($(O)!.425!(L)$);
 \else \coordinate (X) at ($(O)!.425!(L)$);\coordinate (A) at ($(O)!.82!(L)$);\fi
 \ifnum#2=1 \coordinate (E) at (0,1.49);\coordinate (B) at (0,.68);
 \else \coordinate (E) at (0,.68);\coordinate (B) at (0,1.49);\fi
 \ifnum#3=1 \coordinate (A) at (O);\fi
 % X_pm: highlight only the segment between the line-1 attachments of Y_{+pm}.
 \ifnum#3=0 \ifnum#1=1 \draw[ray,draw=gold,line width=.75pt] (A)--(X);\fi\fi
 \coordinate (V) at (.88,.78);
 \ifnum#3=1 \draw[under,wav] (A)--(V);\else
 \ifnum#1=1 \draw[under,wav,momentum] (A)..controls (-.53,.08) and (.35,.36)..(V);\else
 \draw[under,wav,momentum] (A)..controls (-.99,.30) and (-.12,0)..(V);\fi\fi
 \draw[wav] (P)--(V);
 \ifnum#3=1 \draw[wav] (B)--(V);\else \draw[wav,momentum] (B)--(V);\fi
 \draw[under,exchange] (X)..controls ($(X)+(0,.60)$) and ($(E)+(-.63,0)$)..(E);
 \ifnum#3=0
  \ifnum#2=1 \node[mom] at (.41,.95) {$b$};
 \else\node[mom] at (.57,1.34) {$b$};\fi
  \node[mom] at (-.34,.40) {$a$};
 \fi
 \foreach \name in {O,X,E,A,B,V,P} \node[dot] at (\name) {};
 \ifnum#3=1 \fill[gold] (O) circle(2.2pt);\draw[gold,line width=.75pt] (O) circle(3.5pt);\fi}
% The H topology is displayed with its mixed numerator in Fig. 3.
\node[anchor=west,font=\small\bfseries] at (-1.75,6.10) {Y and exchange};
\begin{scope}[shift={(0,3.67)}] \qY{1}{1}{0} \node at (0,-1.14) {$\mathcal{Y}_{++}$};\end{scope}
\begin{scope}[shift={(4.16,3.67)}] \qY{1}{-1}{0} \node at (0,-1.14) {$\mathcal{Y}_{+-}$};\end{scope}
\begin{scope}[shift={(8.32,3.67)}] \qY{-1}{1}{0} \node at (0,-1.14) {$\mathcal{Y}_{-+}$};\end{scope}
\begin{scope}[shift={(12.48,3.67)}] \qY{-1}{-1}{0} \node at (0,-1.14) {$\mathcal{Y}_{--}$};\end{scope}
\node[anchor=west] at (-1.75,2.00) {Mixed $\xi_{12}\xi_{23}\quad Y_{\pm\pm}:\ 2b_1$};
\node[anchor=east] at (14.25,2.00) {Square $\xi_{12}^2\quad U_{\pm\pm}:\ (a-b)_3$};
\draw[ink!25,line width=.45pt] (-1.75,1.65)--(14.25,1.65);
\node[anchor=west,font=\small\bfseries] at (-1.75,1.35) {T and exchange};
\begin{scope}[shift={(4.16,-.91)}] \qY{1}{1}{1} \node at (0,-1.13) {$T_+:\ 1$};\end{scope}
\begin{scope}[shift={(8.32,-.91)}] \qY{1}{-1}{1} \node at (0,-1.13) {$T_-:\ 1$};\end{scope}
\node[anchor=west] at (-1.75,-2.04) {Mixed $\xi_{12}\xi_{23}$};
\end{tikzpicture}
\endgroup}
\caption{The signs label the orderings on lines 1 and 2 for Y and on line 2 for T. A $+$ places the orange exchange farther from the cusp. Circles mark pinches. The reflection $\sigma$ interchanges the outer lines.}
\label{v39:fig:quadrep}
\end{figure*}

Next, we dress these topologies with numerator ans\"atze satisfying
UV power-counting constraints, including pinches subject to the
same criteria. Matching the ansatz to the two web functions with
their exponentiated color factors~\cite{GSW} reveals remarkable
cancellations within and across families, leaving only nine diagrams:
four top-level masters and five pinches.
Figures~\ref{v39:fig:linearrep} and~\ref{v39:fig:quadrep} specify the
component numerators for each angular structure, while the full master
numerators are given below.

In the sector linear in $\xi_{ij}$, only the master $\mathcal H$ and its pinches contribute. These include the single eikonal pinch $\mathcal S$, obtained by moving the inner attachment on line~2 to the cusp, and the two-line pinches denoted by $S_\triangle(i,i,j)$ and $S_\triangle(i,j,j)$ in Fig.~\ref{v39:fig:linearrep}. With $X_i=X\cdot v_i$, the full $\mathcal H$ and $\mathcal S$ numerators are
\begin{equation}
\begin{aligned}
 \mathcal N_H&=4q_2(n_{13}p_2-n_{12}p_3-n_{23}q_1)\\
 &\quad-2n_{12}n_{23}(q-p)^2,\\
 \mathcal N_S&=2n_{12}s_3+n_{23}(s+q)_1+2n_{13}q_2.
\end{aligned}
\label{component:HS}
\end{equation}

The two-line pinches are obtained by identifying two Wilson lines in $S_\triangle$, the $n_{13}$ component of $\mathcal S$. Equivalently, $S_\triangle(2,2,3)$ follows from pinching the eikonal propagator on line~1 of $\mathcal H$ and summing the two orderings on line~2, while $S_\triangle(1,3,3)$ follows from canceling the $q$ eikonal denominator of $\mathcal S$.

In the sector quadratic in $\xi_{ij}$, in addition to $\mathcal H$, all three $\mathcal Y$ masters and their pinches $\mathcal T_\pm$ contribute (Fig.~\ref{v39:fig:quadrep}). The $\mathcal Y$ masters include an exchange between lines 1 and 2, and all four orderings share the numerator
\begin{equation}
 \mathcal N_Y=n_{12}\big[2n_{23}b_1-2n_{13}a_2+n_{12}(a-b)_3\big].
 \label{component:Y}
\end{equation}
The cusp pinches $\mathcal T_\pm$ of $\mathcal Y_{+\pm}$ have numerator $n_{12}n_{23}$. Exchanging lines 1 and 2 interchanges $a$ and $b$ and reverses the numerator, giving $\mathcal Y_{-+}=-\mathcal Y_{+-}^{(12)}$. Intriguingly, $\mathcal N_Y$ and $\mathcal N_S$ share the same structure.

Remarkably, after factoring out the corresponding monomials in $\xi_{ij}$, each diagram component in Figs.~\ref{v39:fig:linearrep} and~\ref{v39:fig:quadrep} admits a constant-coefficient $d\log$ representation in four dimensions.

\emph{Web functions.}---We now express the web functions in terms of the master diagrams. Through quadratic order, the web functions $w_1$ and $w_{2,i}$ are generated by symmetry transformations acting on two seeds,
\begin{equation}
\begin{aligned}
 w_1&=\tfrac12(1-\sigma)(1+\rho+\rho^2)\,\mathcal I_1,\\
 w_{2,2}&=\tfrac12(1+\sigma)\,\mathcal I_{2,2}.
\end{aligned}
\label{component:quadraticassembly}
\end{equation}
The reflection $\sigma=(13)$ and cycle $\rho=(123)$ act on labels, momenta and orderings, rightmost first. Cyclic permutations of $w_{2,2}$ give $w_{2,1}$ and $w_{2,3}$.

In the antisymmetric projection, the UV $\eps$-poles of the two-line pinches cancel and $\mathcal Y_{+-}$ and $\mathcal Y_{-+}$ contribute equally. The seed for $w_1$ can thus be chosen as
\begin{subequations}\label{component:linearseeds}
\begin{equation}
 \mathcal I_1=\mathcal H+4n_{13}S_\triangle+2\mathcal T_++\mathcal Y_{+-}.
 \label{component:linearseed1}
\end{equation}
By contrast, the two-line pinches $S_\triangle(2,2,3)$ and $S_\triangle(1,3,3)$ are retained in the seed for $w_{2,2}$,
\begin{equation}
\begin{aligned}
 \mathcal I_{2,2}
 &=\mathcal H+\mathcal S+2\mathcal T_-\\
 &\quad+\tfrac12 n_{23}S_\triangle(2,2,3)
       +\tfrac14 n_{13}S_\triangle(1,3,3)\\
 &\quad+\tfrac12\big[\mathcal T_+-\mathcal T_--(1\leftrightarrow2)\big]\\
 &\quad+\tfrac12\big[\mathcal Y_{++}+\mathcal Y_{+-}
                     -\mathcal Y_{-+}-\mathcal Y_{--}\big].
\end{aligned}
\label{component:linearseed22}
\end{equation}
\end{subequations}

For the antisymmetric tripole, further simplifications become manifest in position space, where $\mathcal N_H$ becomes a differential operator acting on the propagators. After separating the pinches and integrating over the outer-line attachments, radial inversion symmetry~\cite{StaticCharges,MGEW} ensures equal simple UV poles for the two H orderings on line~2. These cancel in the antisymmetric projection, leaving
\begin{equation}
\begin{aligned}
 \mathcal I_1 &\rightarrow 4n_{13}S_\triangle-2n_{23}S_\times\\
 &\quad+\mathcal Y_{+-}+2\mathcal T_+
       +2\mathcal X_+-2\mathcal X_-,
\end{aligned}
\label{component:seedone-simplified}
\end{equation}
where $\mathcal X_\pm=n_{12}n_{23}X_\pm$, with $X_\pm$ the unit-numerator diagram obtained by pinching the orange eikonal segment of $\mathcal Y_{+\pm}$ in Fig.~\ref{v39:fig:quadrep}. Thus the H topology contributes to $F_1$ only through its pinches, explaining the hierarchy in analytic complexity between $F_1$ and $F_{2,i}$ (Sec.~\ref{sec:results}).

\section{Projected differential equations}
\label{sec:regulatorsDE}

To extract the UV poles of the web integrals in $D=4-2\eps$, we employ the single-line infrared regularization of Ref.~\cite{HMY}, with the regulator-dependent numerator corrections given in Sec.~\ref{dr:sec}. The \emph{subtracted webs} $\bar w$ combine the regulated bare webs with lower-loop commutators~\cite{GSWrenorm,GSW}. With $w_1$ and $w_{2,i}$ denoting the coefficients of $C_A\Trp/2$ and $\T_{iijk}$ in the three-loop bare logarithm, respectively, we obtain
\begin{equation}
 F_1^{(3)}=-3N_c[\bar w_1]_{-1},\qquad
 F_{2,i}^{(3)}=-6[\bar w_{2,i}]_{-1},
 \label{renorm}
\end{equation}
where $[\,\cdot\,]_{-1}$ denotes the coefficient of $1/\eps$.

The master diagrams and their pinches give rise to two systems of DEs. The $\mathcal Y$ family is solved by the canonical DE method described in the companion \emph{Letter}~\cite{partII}. Here we focus on the $\mathcal H$ family, whose DEs couple to the quartic-vertex topology obtained by contracting the central propagator of H in Fig.~\ref{v39:fig:linearrep}. Its maximal cut defines a K3 surface. Although absent from the web integrands, this topology reappears upon integration-by-parts (IBP) reduction.

Of the 112 master integrals in the $\mathcal H$ family, 98 form a canonical basis, leaving only two noncanonical blocks~\cite{partII}: six integrals in the quartic-vertex sector ($\boldsymbol h$) and eight in the top H sector ($\boldsymbol t$). After rescaling $\boldsymbol h$ by powers of $\eps$, we obtain
\[
\begin{aligned}
 \dd\boldsymbol h&=B(\eps)\boldsymbol h+\boldsymbol S_h,\\
 \dd\boldsymbol t&=C(\eps)\boldsymbol t+\eps K(\eps)\boldsymbol h+\boldsymbol S_t,
\end{aligned}
\]
where $\boldsymbol S_{h,t}$ involve the 98 canonical integrals, and $B,K$ are regular at $\eps=0$. Numerical results obtained with \textsc{AMFlow}~\cite{AMFlow} indicate that the master integrals in $\boldsymbol h$ start at \emph{different} orders in $\eps$. Expanding $\boldsymbol h=\sum_{n\geq-4}\eps^n\boldsymbol h_n$, we obtain
\[
 \dd\boldsymbol h_n=B_0\boldsymbol h_n+\boldsymbol s_n,
\]
with $\boldsymbol s_n$ fixed by lower sectors and preceding orders. For $n=-4,-3,-2,-1$, only two, two, four and five components are nonzero, respectively. Constraints from the vanishing components, together with their derivatives, fix the first three orders algebraically and the fourth by polylogarithmic integration. These four orders suffice to determine $\boldsymbol t$ through $\eps^0$ in terms of polylogarithms, and hence its contribution to the web functions.

The direct IBP reduction of the $\mathcal H$ contribution to the web functions still involves the unknown $\boldsymbol h_0$. Remarkably, this dependence drops out of the differential equations projected onto the normalized $d\log$ combinations entering the web functions. To see this, we decompose the $\mathcal H$ contribution to the simple pole in each color channel as
\[
 \widehat{\mathcal H}=\xi_{12}\xi_{23}\widehat H_{\square}
            +\xi_{12}\widehat H_{\parallel}
            +\xi_{23}\widehat H_{\times}
            +\xi_{13}\widehat H_{\triangle}.
\]
Let $I$ denote the master integrals with $\dd I=\mathbb A I$, and $W_{\mathrm{id}}$ the IBP rows including the angular normalization factors in Eq.~(\ref{kin}), where $\mathrm{id}\in\{\square,\parallel,\times,\triangle\}$ labels the angular structures in Fig.~\ref{v39:fig:linearrep}. Holding the external monomials in $\xi_{ij}$ fixed, we obtain
\begin{subequations}\label{row}
\begin{align}
 \widehat H_{\mathrm{id}}&=[W_{\mathrm{id}}I]_{-1},\label{row:pole}\\
 \dd\widehat H_{\mathrm{id}}&=[(\dd W_{\mathrm{id}}+W_{\mathrm{id}}\mathbb A) I]_{-1}.
 \label{row:derivative}
\end{align}
\end{subequations}
In all three angular directions, the coefficients of the unknown functions vanish:
\[
 \left.\dd\widehat H_{\mathrm{id}}\right|_{\boldsymbol h_0}=0.
\]
Decoupling occurs separately for each diagram component. The $\boldsymbol h_0$ contributions cancel on the right-hand side of Eq.~\eqref{row:derivative} for $\widehat H_{\square}$ and $\widehat H_{\parallel}$, and are already absent in Eq.~\eqref{row:pole} for $\widehat H_{\times}$ and $\widehat H_{\triangle}$.

Consequently, the seven required combinations of top-sector integrals and 28 lower-sector integrals form a closed system of differential equations that can be brought into canonical d log form~\cite{Henn}. We impose the absence of logarithmic singularities at apparent poles of the DEs in the Euclidean region as boundary conditions. Combining these constraints with boundary data obtained using \mbox{\textsc{AMFlow}}~\cite{AMFlow}, we integrate the system in terms of GPLs~\cite{Goncharov} using \texttt{HyperInt}~\cite{Panzer}.

\section{Integrated results and symbol constraints}
\label{sec:results}
\begingroup

\setlength{\abovedisplayskip}{6pt plus 1pt minus 2pt}
\setlength{\belowdisplayskip}{6pt plus 1pt minus 2pt}
\setlength{\abovedisplayshortskip}{3pt plus 1pt minus 1pt}
\setlength{\belowdisplayshortskip}{4pt plus 1pt minus 1pt}
Our results for the coefficients in Eq.~(\ref{main}) are pure weight-five functions, with remarkably different analytic structures for the two color projections.

For $F_1$, antisymmetry reduces the fifteen nonzero $A_{abc}$ to $A_{100}$, $A_{200}$, $A_{110}$ and $A_{210}$. Each is a sum of products of single-variable harmonic polylogarithms (HPLs)~\cite{RemiddiVermaseren} with alphabet
\[
 \mathcal A_{F_1}=\{x_{12},x_{23},x_{13},1\pm x_{12},1\pm x_{23},1\pm x_{13}\}.
\]
Two coefficients illustrate this simplicity:
\begin{align}
 A_{100}={}&-\tfrac83\ln x_{12}\,(\ln^2 x_{23}-\ln^2 x_{13})\nonumber\\
 &\times(4\pi^2+2\ln^2 x_{12}+\ln^2 x_{23}+\ln^2 x_{13}),\label{A100}\\[2pt]
 A_{200}={}&16(\ln^2 x_{23}-\ln^2 x_{13})\nonumber\\
 &\times\big[\zeta_3-\Li_3(x_{12}^2)+\ln x_{12}\,\Li_2(x_{12}^2)\nonumber\\
 &\qquad+\tfrac13\ln^3 x_{12}+\tfrac16\pi^2\ln x_{12}\big].
 \label{A200}
\end{align}
The remaining two independent coefficients involve single-variable HPLs of weight up to four. All four coefficients are given in a common basis in Eqs.~(\ref{v39:supp:indexA100})--(\ref{v39:A210}) of the Supplemental Material.

For $F_{2,2}$, exchanging lines 1 and 3 gives $B_{abc}(x_{12},x_{23},x_{13})=B_{bac}(x_{23},x_{12},x_{13})$. This symmetry and two identities reduce the thirteen nonzero $B_{abc}$ to six independent functions (Sec.~\ref{supp:explicit}). Their alphabet is
\[
 \begin{aligned}
 \mathcal A_{F_2}={}&\mathcal A_{F_1}\cup\{1+x_{12}x_{23}x_{13},\\
 &x_{12}+x_{23}x_{13},x_{23}+x_{12}x_{13},\\
 &x_{13}+x_{12}x_{23}\}.
 \end{aligned}
\]
The four new letters mix all three angles. While $A_{100}$ contains only logarithms and powers of $\pi$, $B_{100}$ already requires genuinely three-angle functions.

In both tripoles, the cubic sectors originate solely from three-rung ladders and involve only single-variable HPLs~\cite{MGEW,GardiWebPolylog}. Remarkably, $F_1$ retains this simple function space in the linear and quadratic sectors.

\emph{Single-cusp factorization.}---A stronger simplification emerges for $F_1$, as it admits a factorized representation in terms of single-cusp functions even at generic angles, beyond the light-like limit. To make this connection explicit, we take Wilson line~3 lightlike ($x_{23},x_{13}\to0$ at fixed $x_{12}$ and $x_{13}/x_{23}$). The dependence on the lightlike direction becomes purely logarithmic,
\[
 F_1\longrightarrow G(x_{12},s_{12})\ln(x_{13}/x_{23}).
\]
To extend this relation to generic angles, we introduce the normalized generalized cusp anomalous dimension~\cite{CHMS,HH,GHKM},
\begin{equation}
 C(x_{ij},s_{ij})=\Gamma_2(x_{ij},s_{ij})/\Gamma_{\cusp},
 \label{eq:normalizedcusp}
\end{equation}
where $\Gamma_2$ is the angle-dependent cusp anomalous dimension and $\Gamma_{\cusp}$ is the coefficient of $-\ln x_{ij}$ as $x_{ij}\to0$. Its lightlike behavior ensures that $C(x_{23})-C(x_{13})$ reduces to $\ln(x_{13}/x_{23})$. To restore antisymmetry under permutations of the three Wilson lines, we define the bracket
\begin{equation}
 [f,g]=\sum_{\cyc}f(x_{12})\big[g(x_{23})-g(x_{13})\big],
 \label{bracket}
\end{equation}
Here $f(x_{ij})$ denotes $f(x_{ij},s_{ij})$, and the cyclic sum acts on both the cusp and scalar angles. Our explicit result satisfies
\begin{equation}
 F_1=[G,C]+\ord(a_s^4).
 \label{recon}
\end{equation}
Thus $F_1$ is entirely determined by its single-lightlike limit and the generalized cusp anomalous dimension through three loops. Explicit expressions for $G$ and $C$ are given in Sec.~\ref{supp:conventions} of the Supplemental Material.

\emph{Symbol constraints.}---We now carry out a dedicated study of the symbol structure of the second tripole function $F_{2,i}$. In the weight-five symbols of the coefficients in Eq.~(\ref{main}), the letters $1\pm x_{ij}$ combine into $1-x_{ij}^2$. We order the resulting alphabet as
\begin{align}
 \xcal&=(x_{12},x_{23},x_{13}),\quad \dcal=(1-x_{12}^2,1-x_{23}^2,1-x_{13}^2),\nonumber\\
 \mcal&=(1+x_{12}x_{23}x_{13},x_{12}+x_{23}x_{13},\nonumber\\
 &\qquad x_{23}+x_{12}x_{13},x_{13}+x_{12}x_{23}).
 \label{abc}
\end{align}
The first entry lies in $\xcal$. The 2971 distinct words in $F_{2,2}^{(3)}$ use all ten letters.

\begin{figure}[!htb]\centering
\begin{tikzpicture}[x=0.163cm,y=0.163cm,font=\scriptsize]
\begin{scope}[xshift=0.00cm]
\node at (5,11.7) {$1\to2$};
\fill[sea] (0,9) rectangle ++(.89,.89);
\fill[sea] (1,9) rectangle ++(.89,.89);
\fill[sea] (2,9) rectangle ++(.89,.89);
\fill[sea] (3,9) rectangle ++(.89,.89);
\fill[ink!10] (4,9) rectangle ++(.89,.89);
\fill[ink!10] (5,9) rectangle ++(.89,.89);
\fill[gold!83] (6,9) rectangle ++(.89,.89);
\fill[gold!83] (7,9) rectangle ++(.89,.89);
\fill[gold!83] (8,9) rectangle ++(.89,.89);
\fill[gold!83] (9,9) rectangle ++(.89,.89);
\fill[sea] (0,8) rectangle ++(.89,.89);
\fill[sea] (1,8) rectangle ++(.89,.89);
\fill[sea] (2,8) rectangle ++(.89,.89);
\fill[ink!10] (3,8) rectangle ++(.89,.89);
\fill[sea] (4,8) rectangle ++(.89,.89);
\fill[ink!10] (5,8) rectangle ++(.89,.89);
\fill[gold!83] (6,8) rectangle ++(.89,.89);
\fill[gold!83] (7,8) rectangle ++(.89,.89);
\fill[gold!83] (8,8) rectangle ++(.89,.89);
\fill[gold!83] (9,8) rectangle ++(.89,.89);
\fill[sea] (0,7) rectangle ++(.89,.89);
\fill[sea] (1,7) rectangle ++(.89,.89);
\fill[sea] (2,7) rectangle ++(.89,.89);
\fill[ink!10] (3,7) rectangle ++(.89,.89);
\fill[ink!10] (4,7) rectangle ++(.89,.89);
\fill[sea] (5,7) rectangle ++(.89,.89);
\fill[gold!83] (6,7) rectangle ++(.89,.89);
\fill[gold!83] (7,7) rectangle ++(.89,.89);
\fill[gold!83] (8,7) rectangle ++(.89,.89);
\fill[gold!83] (9,7) rectangle ++(.89,.89);
\fill[ink!10] (0,6) rectangle ++(.89,.89);
\fill[ink!10] (1,6) rectangle ++(.89,.89);
\fill[ink!10] (2,6) rectangle ++(.89,.89);
\fill[ink!10] (3,6) rectangle ++(.89,.89);
\fill[ink!10] (4,6) rectangle ++(.89,.89);
\fill[ink!10] (5,6) rectangle ++(.89,.89);
\fill[ink!10] (6,6) rectangle ++(.89,.89);
\fill[ink!10] (7,6) rectangle ++(.89,.89);
\fill[ink!10] (8,6) rectangle ++(.89,.89);
\fill[ink!10] (9,6) rectangle ++(.89,.89);
\fill[ink!10] (0,5) rectangle ++(.89,.89);
\fill[ink!10] (1,5) rectangle ++(.89,.89);
\fill[ink!10] (2,5) rectangle ++(.89,.89);
\fill[ink!10] (3,5) rectangle ++(.89,.89);
\fill[ink!10] (4,5) rectangle ++(.89,.89);
\fill[ink!10] (5,5) rectangle ++(.89,.89);
\fill[ink!10] (6,5) rectangle ++(.89,.89);
\fill[ink!10] (7,5) rectangle ++(.89,.89);
\fill[ink!10] (8,5) rectangle ++(.89,.89);
\fill[ink!10] (9,5) rectangle ++(.89,.89);
\fill[ink!10] (0,4) rectangle ++(.89,.89);
\fill[ink!10] (1,4) rectangle ++(.89,.89);
\fill[ink!10] (2,4) rectangle ++(.89,.89);
\fill[ink!10] (3,4) rectangle ++(.89,.89);
\fill[ink!10] (4,4) rectangle ++(.89,.89);
\fill[ink!10] (5,4) rectangle ++(.89,.89);
\fill[ink!10] (6,4) rectangle ++(.89,.89);
\fill[ink!10] (7,4) rectangle ++(.89,.89);
\fill[ink!10] (8,4) rectangle ++(.89,.89);
\fill[ink!10] (9,4) rectangle ++(.89,.89);
\fill[ink!10] (0,3) rectangle ++(.89,.89);
\fill[ink!10] (1,3) rectangle ++(.89,.89);
\fill[ink!10] (2,3) rectangle ++(.89,.89);
\fill[ink!10] (3,3) rectangle ++(.89,.89);
\fill[ink!10] (4,3) rectangle ++(.89,.89);
\fill[ink!10] (5,3) rectangle ++(.89,.89);
\fill[ink!10] (6,3) rectangle ++(.89,.89);
\fill[ink!10] (7,3) rectangle ++(.89,.89);
\fill[ink!10] (8,3) rectangle ++(.89,.89);
\fill[ink!10] (9,3) rectangle ++(.89,.89);
\fill[ink!10] (0,2) rectangle ++(.89,.89);
\fill[ink!10] (1,2) rectangle ++(.89,.89);
\fill[ink!10] (2,2) rectangle ++(.89,.89);
\fill[ink!10] (3,2) rectangle ++(.89,.89);
\fill[ink!10] (4,2) rectangle ++(.89,.89);
\fill[ink!10] (5,2) rectangle ++(.89,.89);
\fill[ink!10] (6,2) rectangle ++(.89,.89);
\fill[ink!10] (7,2) rectangle ++(.89,.89);
\fill[ink!10] (8,2) rectangle ++(.89,.89);
\fill[ink!10] (9,2) rectangle ++(.89,.89);
\fill[ink!10] (0,1) rectangle ++(.89,.89);
\fill[ink!10] (1,1) rectangle ++(.89,.89);
\fill[ink!10] (2,1) rectangle ++(.89,.89);
\fill[ink!10] (3,1) rectangle ++(.89,.89);
\fill[ink!10] (4,1) rectangle ++(.89,.89);
\fill[ink!10] (5,1) rectangle ++(.89,.89);
\fill[ink!10] (6,1) rectangle ++(.89,.89);
\fill[ink!10] (7,1) rectangle ++(.89,.89);
\fill[ink!10] (8,1) rectangle ++(.89,.89);
\fill[ink!10] (9,1) rectangle ++(.89,.89);
\fill[ink!10] (0,0) rectangle ++(.89,.89);
\fill[ink!10] (1,0) rectangle ++(.89,.89);
\fill[ink!10] (2,0) rectangle ++(.89,.89);
\fill[ink!10] (3,0) rectangle ++(.89,.89);
\fill[ink!10] (4,0) rectangle ++(.89,.89);
\fill[ink!10] (5,0) rectangle ++(.89,.89);
\fill[ink!10] (6,0) rectangle ++(.89,.89);
\fill[ink!10] (7,0) rectangle ++(.89,.89);
\fill[ink!10] (8,0) rectangle ++(.89,.89);
\fill[ink!10] (9,0) rectangle ++(.89,.89);
\draw[white,line width=.64pt](3,0)--++(0,10) (0,7)--++(10,0);
\draw[white,line width=.64pt](6,0)--++(0,10) (0,4)--++(10,0);
\node at (5,-1.7){$12/24$};\end{scope}
\begin{scope}[xshift=2.18cm]
\node at (5,11.7) {$2\to3$};
\fill[sea] (0,9) rectangle ++(.89,.89);
\fill[sea] (1,9) rectangle ++(.89,.89);
\fill[sea] (2,9) rectangle ++(.89,.89);
\fill[sea] (3,9) rectangle ++(.89,.89);
\fill[sea] (4,9) rectangle ++(.89,.89);
\fill[sea] (5,9) rectangle ++(.89,.89);
\fill[sea] (6,9) rectangle ++(.89,.89);
\fill[sea] (7,9) rectangle ++(.89,.89);
\fill[sea] (8,9) rectangle ++(.89,.89);
\fill[sea] (9,9) rectangle ++(.89,.89);
\fill[sea] (0,8) rectangle ++(.89,.89);
\fill[sea] (1,8) rectangle ++(.89,.89);
\fill[sea] (2,8) rectangle ++(.89,.89);
\fill[sea] (3,8) rectangle ++(.89,.89);
\fill[sea] (4,8) rectangle ++(.89,.89);
\fill[sea] (5,8) rectangle ++(.89,.89);
\fill[sea] (6,8) rectangle ++(.89,.89);
\fill[sea] (7,8) rectangle ++(.89,.89);
\fill[sea] (8,8) rectangle ++(.89,.89);
\fill[sea] (9,8) rectangle ++(.89,.89);
\fill[sea] (0,7) rectangle ++(.89,.89);
\fill[sea] (1,7) rectangle ++(.89,.89);
\fill[sea] (2,7) rectangle ++(.89,.89);
\fill[sea] (3,7) rectangle ++(.89,.89);
\fill[sea] (4,7) rectangle ++(.89,.89);
\fill[sea] (5,7) rectangle ++(.89,.89);
\fill[sea] (6,7) rectangle ++(.89,.89);
\fill[sea] (7,7) rectangle ++(.89,.89);
\fill[sea] (8,7) rectangle ++(.89,.89);
\fill[sea] (9,7) rectangle ++(.89,.89);
\fill[sea] (0,6) rectangle ++(.89,.89);
\fill[sea] (1,6) rectangle ++(.89,.89);
\fill[sea] (2,6) rectangle ++(.89,.89);
\fill[sea] (3,6) rectangle ++(.89,.89);
\fill[ink!10] (4,6) rectangle ++(.89,.89);
\fill[ink!10] (5,6) rectangle ++(.89,.89);
\fill[gold!83] (6,6) rectangle ++(.89,.89);
\fill[gold!83] (7,6) rectangle ++(.89,.89);
\fill[gold!83] (8,6) rectangle ++(.89,.89);
\fill[gold!83] (9,6) rectangle ++(.89,.89);
\fill[sea] (0,5) rectangle ++(.89,.89);
\fill[sea] (1,5) rectangle ++(.89,.89);
\fill[sea] (2,5) rectangle ++(.89,.89);
\fill[ink!10] (3,5) rectangle ++(.89,.89);
\fill[sea] (4,5) rectangle ++(.89,.89);
\fill[ink!10] (5,5) rectangle ++(.89,.89);
\fill[gold!83] (6,5) rectangle ++(.89,.89);
\fill[gold!83] (7,5) rectangle ++(.89,.89);
\fill[gold!83] (8,5) rectangle ++(.89,.89);
\fill[gold!83] (9,5) rectangle ++(.89,.89);
\fill[sea] (0,4) rectangle ++(.89,.89);
\fill[sea] (1,4) rectangle ++(.89,.89);
\fill[sea] (2,4) rectangle ++(.89,.89);
\fill[ink!10] (3,4) rectangle ++(.89,.89);
\fill[ink!10] (4,4) rectangle ++(.89,.89);
\fill[sea] (5,4) rectangle ++(.89,.89);
\fill[gold!83] (6,4) rectangle ++(.89,.89);
\fill[gold!83] (7,4) rectangle ++(.89,.89);
\fill[gold!83] (8,4) rectangle ++(.89,.89);
\fill[gold!83] (9,4) rectangle ++(.89,.89);
\fill[gold!83] (0,3) rectangle ++(.89,.89);
\fill[gold!83] (1,3) rectangle ++(.89,.89);
\fill[gold!83] (2,3) rectangle ++(.89,.89);
\fill[gold!83] (3,3) rectangle ++(.89,.89);
\fill[gold!83] (4,3) rectangle ++(.89,.89);
\fill[gold!83] (5,3) rectangle ++(.89,.89);
\fill[gold!83] (6,3) rectangle ++(.89,.89);
\fill[gold!83] (7,3) rectangle ++(.89,.89);
\fill[gold!83] (8,3) rectangle ++(.89,.89);
\fill[gold!83] (9,3) rectangle ++(.89,.89);
\fill[gold!83] (0,2) rectangle ++(.89,.89);
\fill[gold!83] (1,2) rectangle ++(.89,.89);
\fill[gold!83] (2,2) rectangle ++(.89,.89);
\fill[gold!83] (3,2) rectangle ++(.89,.89);
\fill[gold!83] (4,2) rectangle ++(.89,.89);
\fill[gold!83] (5,2) rectangle ++(.89,.89);
\fill[gold!83] (6,2) rectangle ++(.89,.89);
\fill[gold!83] (7,2) rectangle ++(.89,.89);
\fill[gold!83] (8,2) rectangle ++(.89,.89);
\fill[gold!83] (9,2) rectangle ++(.89,.89);
\fill[gold!83] (0,1) rectangle ++(.89,.89);
\fill[gold!83] (1,1) rectangle ++(.89,.89);
\fill[gold!83] (2,1) rectangle ++(.89,.89);
\fill[gold!83] (3,1) rectangle ++(.89,.89);
\fill[gold!83] (4,1) rectangle ++(.89,.89);
\fill[gold!83] (5,1) rectangle ++(.89,.89);
\fill[gold!83] (6,1) rectangle ++(.89,.89);
\fill[gold!83] (7,1) rectangle ++(.89,.89);
\fill[gold!83] (8,1) rectangle ++(.89,.89);
\fill[gold!83] (9,1) rectangle ++(.89,.89);
\fill[gold!83] (0,0) rectangle ++(.89,.89);
\fill[gold!83] (1,0) rectangle ++(.89,.89);
\fill[gold!83] (2,0) rectangle ++(.89,.89);
\fill[gold!83] (3,0) rectangle ++(.89,.89);
\fill[gold!83] (4,0) rectangle ++(.89,.89);
\fill[gold!83] (5,0) rectangle ++(.89,.89);
\fill[gold!83] (6,0) rectangle ++(.89,.89);
\fill[gold!83] (7,0) rectangle ++(.89,.89);
\fill[gold!83] (8,0) rectangle ++(.89,.89);
\fill[gold!83] (9,0) rectangle ++(.89,.89);
\draw[white,line width=.64pt](3,0)--++(0,10) (0,7)--++(10,0);
\draw[white,line width=.64pt](6,0)--++(0,10) (0,4)--++(10,0);
\node at (5,-1.7){$42/94$};\end{scope}
\begin{scope}[xshift=4.36cm]
\node at (5,11.7) {$3\to4$};
\fill[sea] (0,9) rectangle ++(.89,.89);
\fill[sea] (1,9) rectangle ++(.89,.89);
\fill[sea] (2,9) rectangle ++(.89,.89);
\fill[sea] (3,9) rectangle ++(.89,.89);
\fill[sea] (4,9) rectangle ++(.89,.89);
\fill[sea] (5,9) rectangle ++(.89,.89);
\fill[sea] (6,9) rectangle ++(.89,.89);
\fill[sea] (7,9) rectangle ++(.89,.89);
\fill[sea] (8,9) rectangle ++(.89,.89);
\fill[sea] (9,9) rectangle ++(.89,.89);
\fill[sea] (0,8) rectangle ++(.89,.89);
\fill[sea] (1,8) rectangle ++(.89,.89);
\fill[sea] (2,8) rectangle ++(.89,.89);
\fill[sea] (3,8) rectangle ++(.89,.89);
\fill[sea] (4,8) rectangle ++(.89,.89);
\fill[sea] (5,8) rectangle ++(.89,.89);
\fill[sea] (6,8) rectangle ++(.89,.89);
\fill[sea] (7,8) rectangle ++(.89,.89);
\fill[sea] (8,8) rectangle ++(.89,.89);
\fill[sea] (9,8) rectangle ++(.89,.89);
\fill[sea] (0,7) rectangle ++(.89,.89);
\fill[sea] (1,7) rectangle ++(.89,.89);
\fill[sea] (2,7) rectangle ++(.89,.89);
\fill[sea] (3,7) rectangle ++(.89,.89);
\fill[sea] (4,7) rectangle ++(.89,.89);
\fill[sea] (5,7) rectangle ++(.89,.89);
\fill[sea] (6,7) rectangle ++(.89,.89);
\fill[sea] (7,7) rectangle ++(.89,.89);
\fill[sea] (8,7) rectangle ++(.89,.89);
\fill[sea] (9,7) rectangle ++(.89,.89);
\fill[sea] (0,6) rectangle ++(.89,.89);
\fill[sea] (1,6) rectangle ++(.89,.89);
\fill[sea] (2,6) rectangle ++(.89,.89);
\fill[sea] (3,6) rectangle ++(.89,.89);
\fill[sea] (4,6) rectangle ++(.89,.89);
\fill[sea] (5,6) rectangle ++(.89,.89);
\fill[gold!83] (6,6) rectangle ++(.89,.89);
\fill[gold!83] (7,6) rectangle ++(.89,.89);
\fill[gold!83] (8,6) rectangle ++(.89,.89);
\fill[gold!83] (9,6) rectangle ++(.89,.89);
\fill[sea] (0,5) rectangle ++(.89,.89);
\fill[sea] (1,5) rectangle ++(.89,.89);
\fill[sea] (2,5) rectangle ++(.89,.89);
\fill[sea] (3,5) rectangle ++(.89,.89);
\fill[sea] (4,5) rectangle ++(.89,.89);
\fill[sea] (5,5) rectangle ++(.89,.89);
\fill[gold!83] (6,5) rectangle ++(.89,.89);
\fill[gold!83] (7,5) rectangle ++(.89,.89);
\fill[gold!83] (8,5) rectangle ++(.89,.89);
\fill[gold!83] (9,5) rectangle ++(.89,.89);
\fill[sea] (0,4) rectangle ++(.89,.89);
\fill[sea] (1,4) rectangle ++(.89,.89);
\fill[sea] (2,4) rectangle ++(.89,.89);
\fill[sea] (3,4) rectangle ++(.89,.89);
\fill[sea] (4,4) rectangle ++(.89,.89);
\fill[sea] (5,4) rectangle ++(.89,.89);
\fill[gold!83] (6,4) rectangle ++(.89,.89);
\fill[gold!83] (7,4) rectangle ++(.89,.89);
\fill[gold!83] (8,4) rectangle ++(.89,.89);
\fill[gold!83] (9,4) rectangle ++(.89,.89);
\fill[sea] (0,3) rectangle ++(.89,.89);
\fill[sea] (1,3) rectangle ++(.89,.89);
\fill[sea] (2,3) rectangle ++(.89,.89);
\fill[gold!83] (3,3) rectangle ++(.89,.89);
\fill[gold!83] (4,3) rectangle ++(.89,.89);
\fill[gold!83] (5,3) rectangle ++(.89,.89);
\fill[gold!83] (6,3) rectangle ++(.89,.89);
\fill[gold!83] (7,3) rectangle ++(.89,.89);
\fill[gold!83] (8,3) rectangle ++(.89,.89);
\fill[gold!83] (9,3) rectangle ++(.89,.89);
\fill[sea] (0,2) rectangle ++(.89,.89);
\fill[sea] (1,2) rectangle ++(.89,.89);
\fill[sea] (2,2) rectangle ++(.89,.89);
\fill[gold!83] (3,2) rectangle ++(.89,.89);
\fill[gold!83] (4,2) rectangle ++(.89,.89);
\fill[gold!83] (5,2) rectangle ++(.89,.89);
\fill[gold!83] (6,2) rectangle ++(.89,.89);
\fill[gold!83] (7,2) rectangle ++(.89,.89);
\fill[gold!83] (8,2) rectangle ++(.89,.89);
\fill[gold!83] (9,2) rectangle ++(.89,.89);
\fill[sea] (0,1) rectangle ++(.89,.89);
\fill[sea] (1,1) rectangle ++(.89,.89);
\fill[sea] (2,1) rectangle ++(.89,.89);
\fill[gold!83] (3,1) rectangle ++(.89,.89);
\fill[gold!83] (4,1) rectangle ++(.89,.89);
\fill[gold!83] (5,1) rectangle ++(.89,.89);
\fill[gold!83] (6,1) rectangle ++(.89,.89);
\fill[gold!83] (7,1) rectangle ++(.89,.89);
\fill[gold!83] (8,1) rectangle ++(.89,.89);
\fill[gold!83] (9,1) rectangle ++(.89,.89);
\fill[sea] (0,0) rectangle ++(.89,.89);
\fill[sea] (1,0) rectangle ++(.89,.89);
\fill[sea] (2,0) rectangle ++(.89,.89);
\fill[gold!83] (3,0) rectangle ++(.89,.89);
\fill[gold!83] (4,0) rectangle ++(.89,.89);
\fill[gold!83] (5,0) rectangle ++(.89,.89);
\fill[gold!83] (6,0) rectangle ++(.89,.89);
\fill[gold!83] (7,0) rectangle ++(.89,.89);
\fill[gold!83] (8,0) rectangle ++(.89,.89);
\fill[gold!83] (9,0) rectangle ++(.89,.89);
\draw[white,line width=.64pt](3,0)--++(0,10) (0,7)--++(10,0);
\draw[white,line width=.64pt](6,0)--++(0,10) (0,4)--++(10,0);
\node at (5,-1.7){$60/100$};\end{scope}
\begin{scope}[xshift=6.54cm]
\node at (5,11.7) {$4\to5$};
\fill[sea] (0,9) rectangle ++(.89,.89);
\fill[sea] (1,9) rectangle ++(.89,.89);
\fill[sea] (2,9) rectangle ++(.89,.89);
\fill[sea] (3,9) rectangle ++(.89,.89);
\fill[sea] (4,9) rectangle ++(.89,.89);
\fill[sea] (5,9) rectangle ++(.89,.89);
\fill[sea] (6,9) rectangle ++(.89,.89);
\fill[sea] (7,9) rectangle ++(.89,.89);
\fill[sea] (8,9) rectangle ++(.89,.89);
\fill[sea] (9,9) rectangle ++(.89,.89);
\fill[sea] (0,8) rectangle ++(.89,.89);
\fill[sea] (1,8) rectangle ++(.89,.89);
\fill[sea] (2,8) rectangle ++(.89,.89);
\fill[sea] (3,8) rectangle ++(.89,.89);
\fill[sea] (4,8) rectangle ++(.89,.89);
\fill[sea] (5,8) rectangle ++(.89,.89);
\fill[sea] (6,8) rectangle ++(.89,.89);
\fill[sea] (7,8) rectangle ++(.89,.89);
\fill[sea] (8,8) rectangle ++(.89,.89);
\fill[sea] (9,8) rectangle ++(.89,.89);
\fill[sea] (0,7) rectangle ++(.89,.89);
\fill[sea] (1,7) rectangle ++(.89,.89);
\fill[sea] (2,7) rectangle ++(.89,.89);
\fill[sea] (3,7) rectangle ++(.89,.89);
\fill[sea] (4,7) rectangle ++(.89,.89);
\fill[sea] (5,7) rectangle ++(.89,.89);
\fill[sea] (6,7) rectangle ++(.89,.89);
\fill[sea] (7,7) rectangle ++(.89,.89);
\fill[sea] (8,7) rectangle ++(.89,.89);
\fill[sea] (9,7) rectangle ++(.89,.89);
\fill[sea] (0,6) rectangle ++(.89,.89);
\fill[sea] (1,6) rectangle ++(.89,.89);
\fill[sea] (2,6) rectangle ++(.89,.89);
\fill[sea] (3,6) rectangle ++(.89,.89);
\fill[sea] (4,6) rectangle ++(.89,.89);
\fill[sea] (5,6) rectangle ++(.89,.89);
\fill[sea] (6,6) rectangle ++(.89,.89);
\fill[sea] (7,6) rectangle ++(.89,.89);
\fill[sea] (8,6) rectangle ++(.89,.89);
\fill[sea] (9,6) rectangle ++(.89,.89);
\fill[sea] (0,5) rectangle ++(.89,.89);
\fill[sea] (1,5) rectangle ++(.89,.89);
\fill[sea] (2,5) rectangle ++(.89,.89);
\fill[sea] (3,5) rectangle ++(.89,.89);
\fill[sea] (4,5) rectangle ++(.89,.89);
\fill[sea] (5,5) rectangle ++(.89,.89);
\fill[sea] (6,5) rectangle ++(.89,.89);
\fill[sea] (7,5) rectangle ++(.89,.89);
\fill[sea] (8,5) rectangle ++(.89,.89);
\fill[sea] (9,5) rectangle ++(.89,.89);
\fill[sea] (0,4) rectangle ++(.89,.89);
\fill[sea] (1,4) rectangle ++(.89,.89);
\fill[sea] (2,4) rectangle ++(.89,.89);
\fill[sea] (3,4) rectangle ++(.89,.89);
\fill[sea] (4,4) rectangle ++(.89,.89);
\fill[sea] (5,4) rectangle ++(.89,.89);
\fill[sea] (6,4) rectangle ++(.89,.89);
\fill[sea] (7,4) rectangle ++(.89,.89);
\fill[sea] (8,4) rectangle ++(.89,.89);
\fill[sea] (9,4) rectangle ++(.89,.89);
\fill[sea] (0,3) rectangle ++(.89,.89);
\fill[sea] (1,3) rectangle ++(.89,.89);
\fill[sea] (2,3) rectangle ++(.89,.89);
\fill[sea] (3,3) rectangle ++(.89,.89);
\fill[sea] (4,3) rectangle ++(.89,.89);
\fill[sea] (5,3) rectangle ++(.89,.89);
\fill[gold!83] (6,3) rectangle ++(.89,.89);
\fill[sea] (7,3) rectangle ++(.89,.89);
\fill[sea] (8,3) rectangle ++(.89,.89);
\fill[sea] (9,3) rectangle ++(.89,.89);
\fill[sea] (0,2) rectangle ++(.89,.89);
\fill[sea] (1,2) rectangle ++(.89,.89);
\fill[sea] (2,2) rectangle ++(.89,.89);
\fill[sea] (3,2) rectangle ++(.89,.89);
\fill[sea] (4,2) rectangle ++(.89,.89);
\fill[sea] (5,2) rectangle ++(.89,.89);
\fill[sea] (6,2) rectangle ++(.89,.89);
\fill[gold!83] (7,2) rectangle ++(.89,.89);
\fill[sea] (8,2) rectangle ++(.89,.89);
\fill[sea] (9,2) rectangle ++(.89,.89);
\fill[sea] (0,1) rectangle ++(.89,.89);
\fill[sea] (1,1) rectangle ++(.89,.89);
\fill[sea] (2,1) rectangle ++(.89,.89);
\fill[sea] (3,1) rectangle ++(.89,.89);
\fill[sea] (4,1) rectangle ++(.89,.89);
\fill[sea] (5,1) rectangle ++(.89,.89);
\fill[sea] (6,1) rectangle ++(.89,.89);
\fill[sea] (7,1) rectangle ++(.89,.89);
\fill[gold!83] (8,1) rectangle ++(.89,.89);
\fill[sea] (9,1) rectangle ++(.89,.89);
\fill[sea] (0,0) rectangle ++(.89,.89);
\fill[sea] (1,0) rectangle ++(.89,.89);
\fill[sea] (2,0) rectangle ++(.89,.89);
\fill[sea] (3,0) rectangle ++(.89,.89);
\fill[sea] (4,0) rectangle ++(.89,.89);
\fill[sea] (5,0) rectangle ++(.89,.89);
\fill[sea] (6,0) rectangle ++(.89,.89);
\fill[sea] (7,0) rectangle ++(.89,.89);
\fill[sea] (8,0) rectangle ++(.89,.89);
\fill[gold!83] (9,0) rectangle ++(.89,.89);
\draw[white,line width=.64pt](3,0)--++(0,10) (0,7)--++(10,0);
\draw[white,line width=.64pt](6,0)--++(0,10) (0,4)--++(10,0);
\node at (5,-1.7){$96/100$};\end{scope}
\end{tikzpicture}
\caption{Adjacent entries of the $F_{2,2}^{(3)}$ symbol in the order of Eq.~(\ref{abc}). Teal pairs occur, orange pairs are allowed but absent, and gray pairs violate integrability or the first-entry condition. Counts give observed over allowed pairs.}
\label{fig:matrix}
\end{figure}
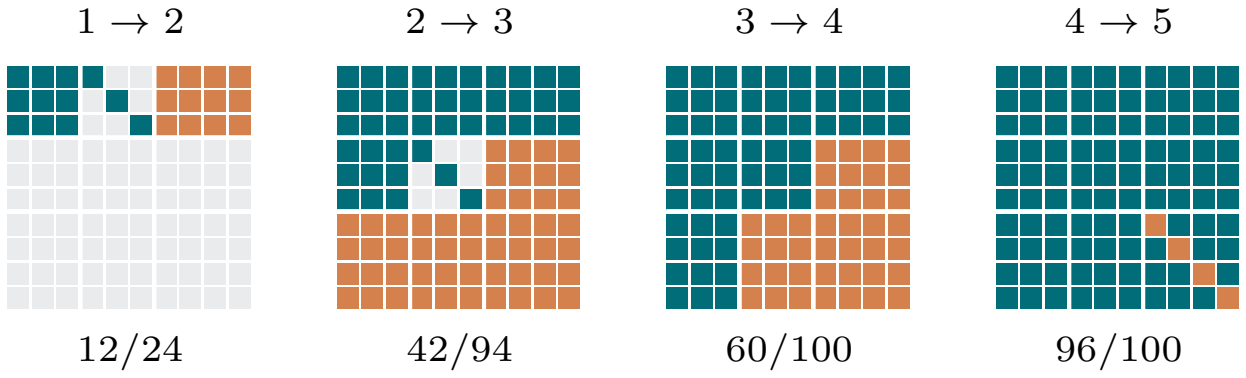

Although integrability and the first-entry condition allow mixed letters in the second entry, they first appear in the third entry of our result (Fig.~\ref{fig:matrix}). In slots three and four, all pairs from $\xcal\cup\dcal$ occur, while mixed letters pair only with letters in $\xcal$, in either order. In slots four and five, only the four pairs $m\otimes m$ with $m\in\mcal$ are absent.

The final two entries obey a further sum rule: for each fixed three-letter prefix, every row and column of the $\dcal\cup\mcal$ submatrix of symbol coefficients sums to zero. The origin of these observed patterns in the singularity structure of the Wilson-line correlator remains to be understood.

We perform an empirical test of the constraining power of the adjacency and final-entry conditions, as detailed in Sec.~\ref{supp:symboltest} of the Supplemental Material.

\endgroup

\section{Outlook}
We have determined the complete three-loop tripole anomalous dimension for supersymmetric Wilson lines at arbitrary generalized cusp angles. Both tripoles are pure weight-five functions, yet their analytic structures differ markedly: $F_1$ obeys the single-cusp reconstruction relation~(\ref{recon}), whereas $F_{2,i}$ involves genuinely three-angle functions. The compact integrand representation yields projected differential equations that close without elliptic contributions at the required order and streamlines the calculation for ordinary Wilson lines in the companion \emph{Letter}~\cite{partII}. It will be interesting to investigate which integrand simplifications and analytic constraints persist at higher loops and higher multiplicities.

\section*{Acknowledgments}
We thank Simon Metayer, Calum Milloy and Zhiming Sun for their collaboration in the early stages of this work. We also thank Ilya Feige and \mbox{Zelong Liu} for useful discussions. This work was supported by the National Natural Science Foundation of China under Grant Nos.~12357077, 12535003, 12375097 and 12547104. GPT Astra~6.2 and 6.3 and Codex (OpenAI) were used to assist with symbolic computations, numerical checks and manuscript preparation. The authors directed and verified these calculations and take full responsibility for all results.

% Relax reference line spacing; keep the BibTeX command outside a local group.
\linespread{1.08}\selectfont
\bibliography{PRL_merged}

\clearpage
\linespread{1}\selectfont
% Supplemental Material follows the main Letter in the same source and PDF.
\onecolumngrid
\pdfbookmark[0]{Supplemental Material}{supplement}
\begin{center}
{\Large\bfseries Supplemental Material\par}
\end{center}
\setcounter{section}{0}
\renewcommand{\thesection}{S\Roman{section}}
\renewcommand{\theHsection}{supp.\arabic{section}}
\setcounter{equation}{0}
\renewcommand{\theequation}{S\arabic{equation}}
\renewcommand{\theHequation}{supp.\arabic{equation}}
\setcounter{figure}{0}
\renewcommand{\thefigure}{S\arabic{figure}}
\renewcommand{\theHfigure}{supp.\arabic{figure}}
\setcounter{table}{0}
\renewcommand{\thetable}{S\arabic{table}}
\renewcommand{\theHtable}{supp.\arabic{table}}

\section{Three-loop web diagrams}
\label{supp:families}

\begin{figure}[!ht]
\centering
\resizebox{.925\linewidth}{!}{% One attachment pattern per two-digit topology group. All rays are unlabelled.
\begingroup
\begin{tikzpicture}[x=1cm,y=1cm,line cap=round,line join=round,
  leg/.style={draw=sea,line width=1.05pt},
  rung/.style={leg,draw=gold},
  across/.style={preaction={draw=white,line width=3.3pt,shorten >=3pt,shorten <=3pt}},
  vertex/.style={circle,fill=ink,inner sep=0pt,minimum size=2.8pt},
  every node/.style={inner sep=0pt,text=ink}]
\newcommand{\famRays}{%
  \coordinate (O) at (0,0);
  \coordinate (L) at (-1.55,-.74);
  \coordinate (R) at (1.55,-.74);
  \coordinate (B) at (0,1.72);
  \foreach \x in {L,R,B}{
    \draw[susyray] (O)--(\x);
    \coordinate (\x n) at ($(O)!.38!(\x)$);
    \coordinate (\x m) at ($(O)!.62!(\x)$);
    \coordinate (\x f) at ($(O)!.86!(\x)$);}
  \node[vertex] at (O) {};}
\newcommand{\famDots}[1]{\foreach \x in {#1}\node[vertex] at (\x) {};}
\newcommand{\famText}[3]{%
 \node[anchor=west,font=\bfseries] at (1.94,.98) {\textcolor{sea}{#1}\enspace #2};
 \node[anchor=north west,align=left,font=\small] at (1.94,.63) {#3};}
\foreach \y in {-1.05,-4.14,-7.23,-10.32}{
 \draw[ink!22,line width=.39pt] (-1.63,\y)--(6.91,\y);
 \draw[ink!22,line width=.39pt] (7.55,\y)--(16.09,\y);}
% 00
\begin{scope}
 \famRays
 \coordinate (U) at (.37,1.05);
 \coordinate (V) at (1.13,.57);
 \coordinate (W) at (.38,.20);
 \draw[leg] (Bf)--(U)--(V)--(W)--(U) (V)--(Rf);
 \draw[leg,across] (Lf) .. controls (-.81,.39) and (-.25,.40) .. (W);
 \famDots{Lf,Rf,Bf,U,V,W}
 \famText{00}{Vertex correction}{A loop corrects the cubic\\vertex that joins all three\\Wilson lines.}
\end{scope}
% 01
\begin{scope}[xshift=9.18cm]
 \famRays
 \draw[leg] (Ln) to[bend right=17] (Rm)
        (Lf) to[bend right=16] (Rf)
        (Rn) to[bend right=25] (Bf);
 \famDots{Ln,Lf,Rn,Rm,Rf,Bf}
 \famText{01}{Double exchange}{Two exchanges join one pair\\of lines. A third exchange\\reaches the remaining line.}
\end{scope}
% 02
\begin{scope}[yshift=-3.09cm]
 \famRays
 \coordinate (U) at (.81,.75);
 \draw[leg] (Bn) to[bend right=8] (U) to[bend right=8] (Bf)
             (U) to[bend left=8] (Rf);
 \draw[rung] (Lf) to[bend right=16] (Rn);
 \famDots{Lf,Rn,Rf,Bn,Bf,U}
 \famText{02}{Cubic vertex and exchange}{The cubic vertex has one leg\\on the line it shares with\\the exchange.}
\end{scope}
% 03
\begin{scope}[shift={(9.18,-3.09)}]
 \famRays
 \draw[leg] (Ln) .. controls (-.38,.57) and (-1.73,.13) .. (Lf)
       (Lm) to[bend right=16] (Rf)
       (Rn) to[bend right=24] (Bf);
 \famDots{Ln,Lm,Lf,Rf,Rn,Bf}
 \famText{03}{Self-exchange on an end line}{The self-exchange straddles\\the attachment of a single\\exchange.}
\end{scope}
% 04
\begin{scope}[yshift=-6.18cm]
 \famRays
 \coordinate (U) at (.79,.62);
 \coordinate (D) at (0,.39);
 \draw[leg] (D) to[bend right=8] (U) to[bend right=8] (Bm)
        (U) to[bend left=9] (Rf);
 \draw[rung] (Lf) to[bend left=28] (Bf);
 \famDots{Lf,D,Bm,Bf,U,Rf}
 \famText{04}{Cubic vertex and exchange}{The cubic vertex has two legs\\on the line it shares with\\the exchange.}
\end{scope}
% 05
\begin{scope}[shift={(9.18,-6.18)}]
 \famRays
 \coordinate (D) at (0,.27);
 \coordinate (E) at (0,.70);
 \coordinate (F) at (0,1.10);
 \draw[leg] (D) .. controls (.97,.24) and (.97,1.51) .. (Bf)
       (Lf) to[bend left=27] (F);
 \draw[leg,across] (E) to[bend left=8] (Rf);
 \famDots{Lf,D,E,F,Bf,Rf}
 \famText{05}{Self-exchange on a shared line}{The self-exchange lies on the\\line common to the other\\two exchanges.}
\end{scope}
% 06
\begin{scope}[yshift=-9.27cm]
 \famRays
 \draw[leg] (Lf) to[bend right=18] (Rn)
       (Rf) to[bend right=22] (Bn)
       (Bf) to[bend right=22] (Ln);
 \famDots{Lf,Rn,Rf,Bn,Bf,Ln}
 \famText{06}{Three pairwise exchanges}{Each pair of Wilson lines\\is joined by a single\\exchange.}
\end{scope}
% 07
\begin{scope}[shift={(9.18,-9.27)}]
 \famRays
 \coordinate (U) at (.79,.63);
 \draw[leg] (Bf) to[bend left=6] (U) to[bend left=6] (Rn);
 \draw[leg,across] (Ln) .. controls (-.48,.42) and (.10,.55) .. (U);
 \draw[rung] (Lf) to[bend right=14] (Rf);
 \famDots{Ln,Rn,Bf,Lf,Rf,U}
 \famText{07}{Y and exchange}{A cubic vertex joins all three\\lines. The extra exchange\\joins two of them.}
\end{scope}
% 08
\begin{scope}[yshift=-12.36cm]
 \famRays
 \coordinate (U) at (-.95,.37);
 \coordinate (V) at (.95,.37);
 \draw[leg] (Lf) to[bend left=7] (U) to[bend left=7] (Bf)
     (Bn) to[bend left=7] (V) to[bend left=7] (Rf);
 \draw[leg,across] (U)--(V);
 \famDots{Lf,Rf,Bf,Bn,U,V}
 \famText{08}{H diagram}{The two attachments on the\\repeated line meet different\\cubic vertices.}
\end{scope}
% 09
\begin{scope}[shift={(9.18,-12.36)}]
 \famRays
 \coordinate (U) at (-.88,.72);
 \coordinate (V) at (.88,.55);
 \draw[leg] (Lf) to[bend left=7] (U) to[bend left=7] (Bf)
     (Rn) to[bend left=7] (V) to[bend left=7] (Rf);
 \draw[leg,across] (U)--(V);
 \famDots{Lf,Rn,Rf,Bf,U,V}
 \famText{09}{Double attachment}{The two attachments on the\\repeated line meet the same\\cubic vertex.}
\end{scope}
\end{tikzpicture}
\endgroup}
\caption{Three-loop topologies. Double strokes denote Wilson lines. Dots mark vertices and attachments. In families 02, 04 and 07, orange denotes the exchange accompanying the cubic vertex.}
\label{fig:families}
\end{figure}
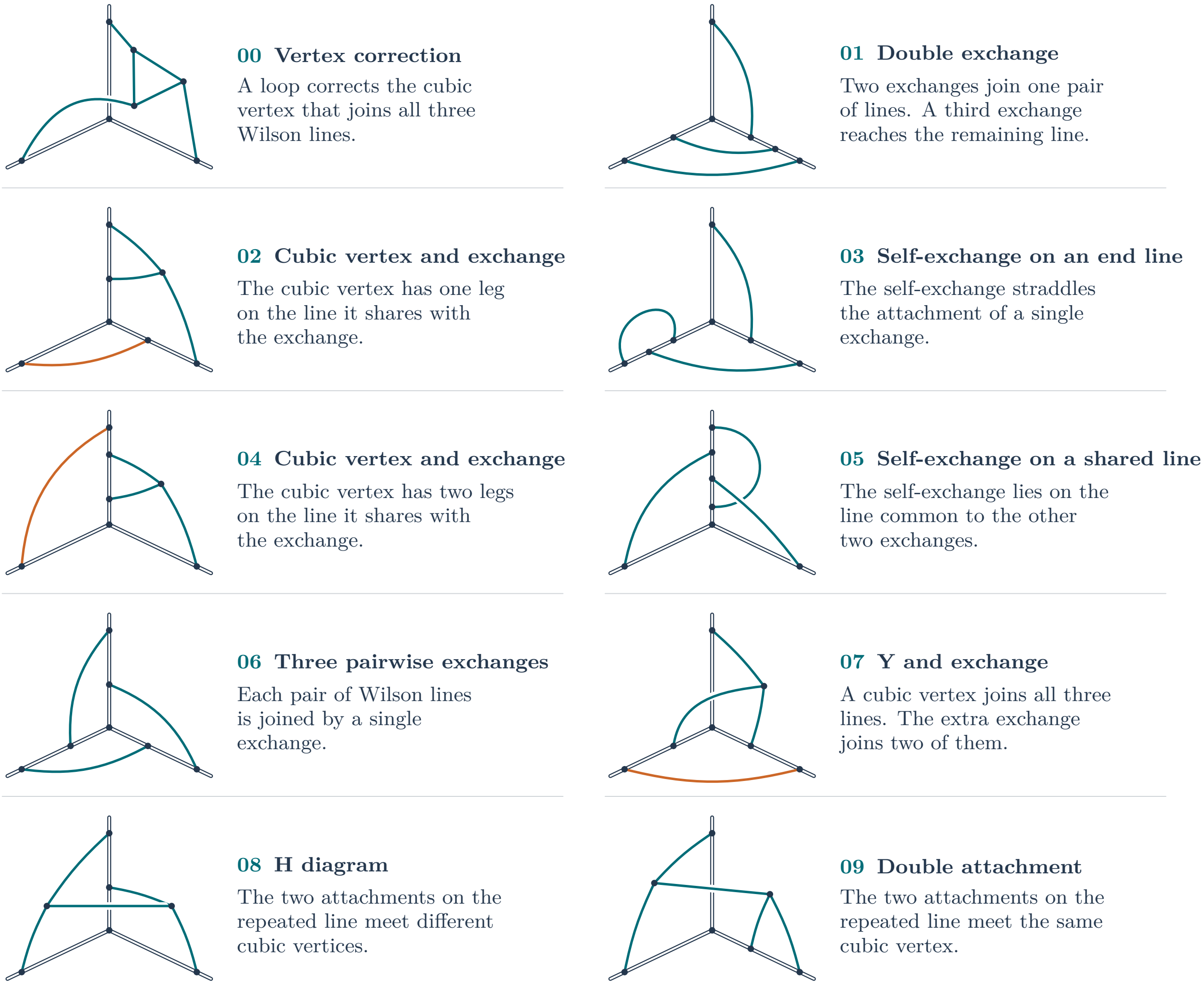

The 235 diagrams of Sec.~\ref{sec:masterdiagrams} fall into ten topological families. Figure~\ref{fig:families} shows one attachment ordering per family, identifying diagrams related by permutations of the Wilson lines. Families 03 and 05 are boomerang topologies~\cite{Boomerang}.

In the linear sector, the self-energy contribution from family 02 cancels against the corresponding part of the vertex correction in family 00 for $F_1$, and cancels in pairs for $F_{2,i}$. This leaves families 00, 08 and 09 in Fig.~\ref{fig:families}.

\clearpage
\section{Empirical test of the symbol constraints}
\label{supp:symboltest}
Motivated by symbol-bootstrap studies~\cite{boot,SequentialDiscontinuities},
we perform an empirical test of the constrained symbol ansatz.
The symbol constraints of Sec.~\ref{sec:results}, supplemented by symmetry and regularity conditions, reduce the number of free parameters from $136\,344$ to $124$ (Table~\ref{tab:counts}). At $s_{ij}=0$, matching the symbols of the logarithmic
and finite terms in the three single-lightlike limits to our explicit
result fixes 62 and 57 independent combinations, respectively.
The two coincident-line configurations $(x_{12},x_{23},x_{13})=(x,x,-1)$ and
$(x,-1,x)$ fix the remaining five parameters. Thus the symbol is
uniquely determined within the constrained ansatz.

\begin{table}[!ht]
\centering\small
\begin{tabular*}{.68\linewidth}{@{\extracolsep{\fill}}lr@{}}
\toprule
Cumulative constraint & Dimension\\ \midrule
Integrability & $136\,344$\\
First entry in $\xcal$ & $14\,716$\\
Observed pairs irrespective of position & $10\,439$\\
Observed pairs at each position & 3224\\
Final row and column sums & 2600\\
Inversion parities & 344\\
Exchange of lines 1 and 3 & 182\\
Regularity at $x_{ij}=1$, $ij\in\{12,23,13\}$ & 124\\
Three limits with one lightlike line & 5\\
Two coincident-line configurations & 0\\ \bottomrule
\end{tabular*}
\caption{Number of free parameters in the symbol of $F_{2,2}^{(3)}$ after each successive constraint, summed over all thirteen prefactors and including shuffle products.}
\label{tab:counts}
\end{table}

% Finite residual energy, fixed on physical line 2.
\section{Restoring the infrared regulator \texorpdfstring{$\delta$}{delta}}
\label{dr:sec}
The integrand representation of Sec.~\ref{sec:masterdiagrams} is constructed at $\delta=0$. In the single-line regularization of Sec.~\ref{sec:regulatorsDE}, the regulator dependence must be restored in the master numerators as well as in the eikonal denominators. The terms proportional to $\delta$ in the numerators cannot be neglected: upon integration, inverse powers of $\delta$ can compensate this factor, yielding $\mathcal O(\delta^0)$ corrections to the $1/\epsilon$ poles of the web functions. To minimize these corrections, we evaluate representative angular components in all color channels and use cyclic symmetry to reconstruct the full web functions at the level of the UV-subtracted simple poles.

Here we place the regulator on physical line~2, shifting its ordered denominators by $-\delta$ after each permutation. We choose the components $\xi_{12}$, $\xi_{13}^2$ and $\xi_{12}\xi_{13}$ for the linear, squared and mixed terms, respectively. With these choices the linear H and S numerators and the squared Y numerators are unchanged. For the linear part of $w_1$, the cyclic representation of Eq.~(\ref{component:quadraticassembly}) directly yields $[\bar w_1]_{-1}$ after integration. Below we give the required mixed-sector shift and, for reference, the additional shift if the linear $\xi_{13}$ component of $w_{2,2}$ is evaluated directly,
\[
\begin{aligned}
 \mathcal S\qquad &\mathcal N_S \longrightarrow \mathcal N_S-\tfrac12\delta n_{13}
 &&\text{for }\xi_{13}\text{ in both orderings of }w_{2,2},\\[2pt]
 Y_{--}\qquad &2b_2\longrightarrow 2b_2+\delta
 &&\text{in Fig.~\ref{v39:fig:quadrep} with }(1,2,3)\to(2,1,3).
\end{aligned}
\]
The $\mathcal S$ shift is inside the common factor $1/2$, and the two-line contact in Eq.~(\ref{component:linearseed22}) is retained. In $Y_{--}$, $b$ flows from line~1 into the cubic vertex and $b_2=b\cdot v_2$. The shift enters $(w_{2,1},w_{2,2},w_{2,3})$ with weights $(-1,+1,0)/4$.

\clearpage
\section{Explicit results for \texorpdfstring{$A_{abc}$, $B_{abc}$ and $G_i$}{Aabc, Babc and Gi}}
\label{supp:explicit}
We use $(y,z,k)=(x_{12},x_{23},x_{13})$. Section~\ref{app:table} defines the functions $G_i$ used in both sets of coefficients.

\subsection{Antisymmetric tripole coefficients}
\label{app:antisymmetric}
In the basis of harmonic polylogarithms, the four independent coefficients $A_{abc}$ in Eq.~(\ref{main}) read
\begin{align}
 A_{100}={}&-\tfrac83 G_{5}(G_{8}^2-G_{2}^2)
 \big(4\pi^2+2G_{5}^2+G_{8}^2+G_{2}^2\big),\label{v39:supp:indexA100}
\\[2pt]
 A_{200}={}&(G_{8}^2-G_{2}^2)\big[32(G_{34}-G_{33}-G_{35}) +\tfrac83\pi^2G_{5}+16\zeta_3\big],\label{v39:A200}
\\[2pt]
 A_{110}={}&\tfrac83G_{8}\Big[30G_{5}(G_{33}+G_{35}) -60(G_{57}+G_{61})+12(G_{53}+G_{65}) +6\pi^2(G_{13}+G_{17})-3G_{5}^4-\tfrac{11}{2}\pi^2G_{5}^2 \nonumber\\ &\quad -\tfrac{23}{30}\pi^4-2G_{8}^2\big(\tfrac{\pi^2}{6}-2G_{13}-2G_{17}+G_{5}^2\big)\Big] -(y\leftrightarrow z),\label{v39:A110}
\\[2pt]
 A_{210}={}&-G_{8}\Big[32\zeta_3(G_{4}+G_{6})-8\zeta_3G_{5} +8\pi^2G_{5}(G_{4}+G_{6})-\tfrac83\pi^2(G_{13}+G_{17}) \nonumber\\ &\quad -4\pi^2G_{5}^2-\tfrac{16}{3}G_{5}^4-\tfrac7{45}\pi^4 +80G_{5}(G_{33}+G_{35})+64(G_{53}+G_{65}) \nonumber\\ &\quad -64(G_{52}+G_{54}+G_{64}+G_{66}) -64(G_{57}+G_{61}) -96(G_{56}+G_{58}+G_{60}+G_{62})\Big] \nonumber\\ &-32\big(G_{34}-G_{33}-G_{35}+\tfrac{\pi^2}{12}G_{5}+\tfrac{\zeta_3}{2}\big)\times\big(\tfrac{\pi^2}{6}-2G_{18}-2G_{20}+G_{8}^2\big).
 \label{v39:A210}
\end{align}
In Eq.~(\ref{v39:A110}), the exchange $y\leftrightarrow z$ acts on the entire preceding expression. All other nonzero $A_{abc}$ follow by simultaneously permuting the indices and arguments and multiplying by the sign of the permutation.

\subsection{Coefficients of \texorpdfstring{$F_{2,i}$}{F2,i}}
\label{app:blocks}
The tensor $\T_{iijk}$ in Eq.~(\ref{color}) is twice the normalized tensor of Ref.~\cite{LS}. The subtracted web in the $\T_{2231}$ channel has simple pole $P/\eps$. The counterterm $F_{2,2}^{(3)}/(6\eps)$ cancels this pole, giving $F_{2,2}^{(3)}=-6P$. The thirteen nonzero coefficients $B_{abc}$ in Eq.~(\ref{main}) include this factor and reduce to six independent functions. Exchanging lines 1 and 3 gives
\begin{equation}
\begin{aligned}
 B_{010}(y,z,k)&=B_{100}(z,y,k), & B_{020}(y,z,k)&=B_{200}(z,y,k), & B_{120}(y,z,k)&=B_{210}(z,y,k),\\
 B_{011}(y,z,k)&=B_{101}(z,y,k), & B_{021}(y,z,k)&=B_{201}(z,y,k).
\end{aligned}
\label{app:reflection}
\end{equation}
The two remaining relations are
\begin{align}
 B_{201}(y,z,k)&=-B_{210}(y,k,z)-\tfrac{16}{3} \ln k \ln^2 y(\pi^2+\ln^2 y),\\
 B_{001}(y,z,k)&=\tfrac23 B_{100}(k,y,z)+\tfrac43 \ln k\big[4\pi^2 \ln^2 y+7\ln^4 y+4\ln^2 k\ln^2 z-10\ln^2 y\ln^2 z+3\ln^4 z\big].
 \label{app:permutations}
\end{align}
The permutations act on every GPL letter and its endpoint. The blocks $B_{110}$, $B_{111}$ and $B_{001}$ are symmetric in $y,z$.

In the six expressions below, the arguments of $G_i$ are $(y,z,k)$ unless explicitly permuted. In the basis $R_{ij}=-\xi_{ij}$, \texttt{GPLIndex.wl} gives $P=-F_{2,2}^{(3)}/6$, the coefficient of the UV $\epsilon$-pole. The expressions for $B_{abc}$ include the conversion factor $-6(-1)^{a+b+c}$.
\begin{center}
\begin{tabular}{l l r}
\toprule
Block & Rational prefactor in $F_{2,2}^{(3)}$ & Number of terms \\
\midrule
$B_{100}$ & $\xi_{12}$ & 426 \\
$B_{110}$ & $\xi_{12}\xi_{23}$ & 102 \\
$B_{210}$ & $\xi_{12}^2\xi_{23}$ & 60 \\
$B_{200}$ & $\xi_{12}^2$ & 73 \\
$B_{111}$ & $\xi_{12}\xi_{23}\xi_{13}$ & 84 \\
$B_{101}$ & $\xi_{12}\xi_{13}$ & 70 \\
\midrule
\multicolumn{2}{l}{Total before permutations} & 815 \\
\bottomrule
\end{tabular}
\end{center}
\begingroup
\allowdisplaybreaks[4]
\begin{align}
B_{100}&=-24\zeta_{5}-16\pi^{2}\zeta_{3}-\tfrac{44}{15}\pi^{4}G_{2}+\tfrac{49}{15}\pi^{4}G_{82}-\tfrac{1}{3}\pi^{4}G_{83}+\tfrac{1}{3}\pi^{4}G_{84}+\tfrac{13}{5}\pi^{4}G_{85}-\tfrac{88}{15}\pi^{4}G_{4}\nonumber\\
&\quad+48G_{2}G_{5}\zeta_{3}-24G_{82}G_{5}\zeta_{3}-24G_{83}G_{5}\zeta_{3}-24G_{84}G_{5}\zeta_{3}-24G_{85}G_{5}\zeta_{3}+\tfrac{24}{5}\pi^{4}G_{5}-\tfrac{88}{15}\pi^{4}G_{6}\nonumber\\
&\quad-24G_{82}G_{8}\zeta_{3}+24G_{83}G_{8}\zeta_{3}+24G_{84}G_{8}\zeta_{3}-24G_{85}G_{8}\zeta_{3}+16\pi^{2}G_{5}G_{11}-8\pi^{2}G_{5}G_{90}\nonumber\\
&\quad+4\pi^{2}G_{8}G_{90}-8\pi^{2}G_{5}G_{91}-4\pi^{2}G_{8}G_{91}-8\pi^{2}G_{5}G_{92}-4\pi^{2}G_{8}G_{92}-8\pi^{2}G_{5}G_{93}\nonumber\\
&\quad+4\pi^{2}G_{8}G_{93}-8\pi^{2}G_{5}G_{94}-8\pi^{2}G_{8}G_{94}-24G_{94}\zeta_{3}+8\pi^{2}G_{5}G_{95}+4\pi^{2}G_{8}G_{95}\nonumber\\
&\quad+4\pi^{2}G_{5}G_{96}+8\pi^{2}G_{8}G_{96}+4\pi^{2}G_{5}G_{97}+4\pi^{2}G_{8}G_{97}-8\pi^{2}G_{5}G_{98}+8\pi^{2}G_{8}G_{98}\nonumber\\
&\quad+24G_{98}\zeta_{3}+8\pi^{2}G_{5}G_{99}-4\pi^{2}G_{8}G_{99}+4\pi^{2}G_{5}G_{100}-4\pi^{2}G_{8}G_{100}+4\pi^{2}G_{5}G_{101}\nonumber\\
&\quad-8\pi^{2}G_{8}G_{101}-8\pi^{2}G_{5}G_{102}+8\pi^{2}G_{8}G_{102}-24G_{102}\zeta_{3}+4\pi^{2}G_{5}G_{103}-8\pi^{2}G_{8}G_{103}\nonumber\\
&\quad+4\pi^{2}G_{5}G_{104}-4\pi^{2}G_{8}G_{104}+8\pi^{2}G_{5}G_{105}-4\pi^{2}G_{8}G_{105}-8\pi^{2}G_{5}G_{106}-8\pi^{2}G_{8}G_{106}\nonumber\\
&\quad+24G_{106}\zeta_{3}+4\pi^{2}G_{5}G_{107}+4\pi^{2}G_{8}G_{107}+4\pi^{2}G_{5}G_{108}+8\pi^{2}G_{8}G_{108}+8\pi^{2}G_{5}G_{109}\nonumber\\
&\quad+4\pi^{2}G_{8}G_{109}+32\pi^{2}G_{2}G_{13}-16\pi^{2}G_{82}G_{13}-16\pi^{2}G_{83}G_{13}-16\pi^{2}G_{84}G_{13}-16\pi^{2}G_{85}G_{13}\nonumber\\
&\quad+96G_{13}\zeta_{3}-32\pi^{2}G_{2}G_{15}+20\pi^{2}G_{82}G_{15}+12\pi^{2}G_{83}G_{15}+20\pi^{2}G_{84}G_{15}+12\pi^{2}G_{85}G_{15}\nonumber\\
&\quad-24G_{8}G_{90}G_{15}+24G_{8}G_{91}G_{15}+24G_{8}G_{92}G_{15}-24G_{8}G_{93}G_{15}-24G_{8}G_{95}G_{15}+24G_{8}G_{97}G_{15}\nonumber\\
&\quad+24G_{8}G_{99}G_{15}-24G_{8}G_{100}G_{15}-24G_{8}G_{104}G_{15}+24G_{8}G_{105}G_{15}+24G_{8}G_{107}G_{15}-24G_{8}G_{109}G_{15}\nonumber\\
&\quad-96G_{15}\zeta_{3}+32\pi^{2}G_{2}G_{17}-16\pi^{2}G_{82}G_{17}-16\pi^{2}G_{83}G_{17}-16\pi^{2}G_{84}G_{17}-16\pi^{2}G_{85}G_{17}+96G_{17}\zeta_{3}\nonumber\\
&\quad-16\pi^{2}G_{82}G_{18}+16\pi^{2}G_{83}G_{18}+16\pi^{2}G_{84}G_{18}-16\pi^{2}G_{85}G_{18}+24G_{82}G_{15}G_{19}+20\pi^{2}G_{82}G_{19}\nonumber\\
&\quad-24G_{83}G_{15}G_{19}-20\pi^{2}G_{83}G_{19}+24G_{84}G_{15}G_{19}-12\pi^{2}G_{84}G_{19}-24G_{85}G_{15}G_{19}+12\pi^{2}G_{85}G_{19}\nonumber\\
&\quad+32G_{5}G_{11}G_{19}-24G_{5}G_{96}G_{19}+24G_{5}G_{97}G_{19}+24G_{5}G_{100}G_{19}-24G_{5}G_{101}G_{19}-24G_{5}G_{103}G_{19}\nonumber\\
&\quad+24G_{5}G_{104}G_{19}+24G_{5}G_{107}G_{19}-24G_{5}G_{108}G_{19}-16\pi^{2}G_{5}G_{19}-16\pi^{2}G_{82}G_{20}+16\pi^{2}G_{83}G_{20}\nonumber\\
&\quad+16\pi^{2}G_{84}G_{20}-16\pi^{2}G_{85}G_{20}-24G_{15}G_{114}+24G_{19}G_{114}+4\pi^{2}G_{114}+24G_{15}G_{115}-24G_{19}G_{115}-4\pi^{2}G_{115}\nonumber\\
&\quad-24G_{15}G_{116}+24G_{19}G_{116}+4\pi^{2}G_{116}+24G_{15}G_{117}-24G_{19}G_{117}-4\pi^{2}G_{117}-16\pi^{2}G_{118}-24G_{15}G_{119}\nonumber\\
&\quad-24G_{19}G_{119}-4\pi^{2}G_{119}+12G_{5}G_{8}G_{120}+12G_{15}G_{120}+12G_{19}G_{120}+6\pi^{2}G_{120}-12G_{5}G_{8}G_{121}+12G_{15}G_{121}\nonumber\\
&\quad+12G_{19}G_{121}+6\pi^{2}G_{121}-12G_{5}G_{8}G_{122}+12G_{15}G_{122}+12G_{19}G_{122}+6\pi^{2}G_{122}+12G_{5}G_{8}G_{123}+12G_{15}G_{123}\nonumber\\
&\quad+12G_{19}G_{123}+6\pi^{2}G_{123}-16\pi^{2}G_{124}-24G_{15}G_{125}+24G_{19}G_{125}+4\pi^{2}G_{125}+24G_{15}G_{126}-24G_{19}G_{126}\nonumber\\
&\quad+4\pi^{2}G_{126}+8\pi^{2}G_{127}+16\pi^{2}G_{128}+24G_{15}G_{129}+24G_{19}G_{129}+4\pi^{2}G_{129}-12G_{5}G_{8}G_{130}-12G_{15}G_{130}\nonumber\\
&\quad-12G_{19}G_{130}-6\pi^{2}G_{130}+12G_{5}G_{8}G_{131}-12G_{15}G_{131}-12G_{19}G_{131}-6\pi^{2}G_{131}+12G_{5}G_{8}G_{132}-12G_{15}G_{132}\nonumber\\
&\quad-12G_{19}G_{132}-6\pi^{2}G_{132}-12G_{5}G_{8}G_{133}-12G_{15}G_{133}-12G_{19}G_{133}-6\pi^{2}G_{133}+16\pi^{2}G_{134}+24G_{15}G_{135}\nonumber\\
&\quad-24G_{19}G_{135}-4\pi^{2}G_{135}-8\pi^{2}G_{136}-24G_{15}G_{137}+24G_{19}G_{137}-4\pi^{2}G_{137}-16\pi^{2}G_{138}-24G_{15}G_{139}\nonumber\\
&\quad-24G_{19}G_{139}-4\pi^{2}G_{139}+12G_{5}G_{8}G_{140}+12G_{15}G_{140}+12G_{19}G_{140}+6\pi^{2}G_{140}-12G_{5}G_{8}G_{141}+12G_{15}G_{141}\nonumber\\
&\quad+12G_{19}G_{141}+6\pi^{2}G_{141}-12G_{5}G_{8}G_{142}+12G_{15}G_{142}+12G_{19}G_{142}+6\pi^{2}G_{142}+12G_{5}G_{8}G_{143}+12G_{15}G_{143}\nonumber\\
&\quad+12G_{19}G_{143}+6\pi^{2}G_{143}-16\pi^{2}G_{144}+24G_{15}G_{145}-24G_{19}G_{145}+4\pi^{2}G_{145}+8\pi^{2}G_{146}-24G_{15}G_{147}\nonumber\\
&\quad+24G_{19}G_{147}+4\pi^{2}G_{147}+16\pi^{2}G_{148}+24G_{15}G_{149}+24G_{19}G_{149}+4\pi^{2}G_{149}-12G_{5}G_{8}G_{150}-12G_{15}G_{150}\nonumber\\
&\quad-12G_{19}G_{150}-6\pi^{2}G_{150}+12G_{5}G_{8}G_{151}-12G_{15}G_{151}-12G_{19}G_{151}-6\pi^{2}G_{151}+12G_{5}G_{8}G_{152}-12G_{15}G_{152}\nonumber\\
&\quad-12G_{19}G_{152}-6\pi^{2}G_{152}-12G_{5}G_{8}G_{153}-12G_{15}G_{153}-12G_{19}G_{153}-6\pi^{2}G_{153}+16\pi^{2}G_{154}-8\pi^{2}G_{155}\nonumber\\
&\quad-24G_{15}G_{156}+24G_{19}G_{156}-4\pi^{2}G_{156}+24G_{15}G_{157}-24G_{19}G_{157}-4\pi^{2}G_{157}+64\pi^{2}G_{30}\nonumber\\
&\quad-64\pi^{2}G_{31}+64\pi^{2}G_{32}-64\pi^{2}G_{33}-48G_{90}G_{34}-48G_{91}G_{34}-48G_{92}G_{34}-48G_{93}G_{34}\nonumber\\
&\quad-48G_{94}G_{34}+48G_{95}G_{34}+24G_{96}G_{34}+24G_{97}G_{34}-48G_{98}G_{34}+48G_{99}G_{34}+24G_{100}G_{34}\nonumber\\
&\quad+24G_{101}G_{34}-48G_{102}G_{34}+24G_{103}G_{34}+24G_{104}G_{34}+48G_{105}G_{34}-48G_{106}G_{34}+24G_{107}G_{34}\nonumber\\
&\quad+24G_{108}G_{34}+48G_{109}G_{34}+48\pi^{2}G_{34}-64\pi^{2}G_{35}+64\pi^{2}G_{36}-64\pi^{2}G_{37}+64\pi^{2}G_{38}\nonumber\\
&\quad+24G_{90}G_{43}-24G_{91}G_{43}-24G_{92}G_{43}+24G_{93}G_{43}-48G_{94}G_{43}+24G_{95}G_{43}+48G_{96}G_{43}\nonumber\\
&\quad+24G_{97}G_{43}+48G_{98}G_{43}-24G_{99}G_{43}-24G_{100}G_{43}-48G_{101}G_{43}+48G_{102}G_{43}-48G_{103}G_{43}\nonumber\\
&\quad-24G_{104}G_{43}-24G_{105}G_{43}-48G_{106}G_{43}+24G_{107}G_{43}+48G_{108}G_{43}+24G_{109}G_{43}+24G_{8}G_{162}\nonumber\\
&\quad-24G_{8}G_{163}-24G_{8}G_{164}+24G_{8}G_{165}+12G_{5}G_{167}+12G_{8}G_{167}-12G_{5}G_{168}+12G_{8}G_{168}+12G_{5}G_{169}\nonumber\\
&\quad-12G_{8}G_{169}-12G_{5}G_{170}-12G_{8}G_{170}+24G_{8}G_{171}+24G_{5}G_{172}-24G_{5}G_{173}-24G_{8}G_{173}-12G_{5}G_{175}\nonumber\\
&\quad-12G_{8}G_{175}+12G_{5}G_{176}-12G_{8}G_{176}-12G_{5}G_{177}+12G_{8}G_{177}+12G_{5}G_{178}+12G_{8}G_{178}-24G_{8}G_{179}\nonumber\\
&\quad-24G_{5}G_{180}+24G_{8}G_{180}+24G_{5}G_{181}+12G_{5}G_{183}+12G_{8}G_{183}-12G_{5}G_{184}+12G_{8}G_{184}+12G_{5}G_{185}\nonumber\\
&\quad-12G_{8}G_{185}-12G_{5}G_{186}-12G_{8}G_{186}+24G_{5}G_{187}-24G_{5}G_{188}+24G_{8}G_{188}-24G_{8}G_{189}-12G_{5}G_{191}\nonumber\\
&\quad-12G_{8}G_{191}+12G_{5}G_{192}-12G_{8}G_{192}-12G_{5}G_{193}+12G_{8}G_{193}+12G_{5}G_{194}+12G_{8}G_{194}-24G_{5}G_{195}\nonumber\\
&\quad-24G_{8}G_{195}+24G_{5}G_{196}+24G_{8}G_{197}+192G_{2}G_{53}-96G_{82}G_{53}-96G_{83}G_{53}-96G_{84}G_{53}\nonumber\\
&\quad-96G_{85}G_{53}-192G_{2}G_{59}+120G_{82}G_{59}+72G_{83}G_{59}+120G_{84}G_{59}+72G_{85}G_{59}+192G_{2}G_{65}\nonumber\\
&\quad-96G_{82}G_{65}-96G_{83}G_{65}-96G_{84}G_{65}-96G_{85}G_{65}-96G_{82}G_{68}+96G_{83}G_{68}+96G_{84}G_{68}\nonumber\\
&\quad-96G_{85}G_{68}+120G_{82}G_{70}-120G_{83}G_{70}-72G_{84}G_{70}+72G_{85}G_{70}-192G_{5}G_{70}-96G_{82}G_{72}\nonumber\\
&\quad+96G_{83}G_{72}+96G_{84}G_{72}-96G_{85}G_{72}+24G_{202}-24G_{203}+24G_{204}-24G_{205}-96G_{206}+24G_{207}\nonumber\\
&\quad+12G_{208}+12G_{209}+12G_{210}+12G_{211}-96G_{212}+24G_{213}+24G_{214}+48G_{215}+96G_{216}-24G_{217}-12G_{218}\nonumber\\
&\quad-12G_{219}-12G_{220}-12G_{221}+96G_{222}-24G_{223}-48G_{224}-24G_{225}-96G_{226}+24G_{227}+12G_{228}+12G_{229}\nonumber\\
&\quad+12G_{230}+12G_{231}-96G_{232}+24G_{233}+48G_{234}+24G_{235}+96G_{236}-24G_{237}-12G_{238}-12G_{239}-12G_{240}\nonumber\\
&\quad-12G_{241}+96G_{242}-48G_{243}-24G_{244}-24G_{245}+384G_{73}-384G_{74}+384G_{75}-384G_{76}+288G_{77}\nonumber\\
&\quad-384G_{78}+384G_{79}-384G_{80}+384G_{81}\label{app:B100}
\end{align}

\begin{align}
B_{110}&=2\pi^{4}G_{82}-2\pi^{4}G_{83}-2\pi^{4}G_{84}+2\pi^{4}G_{85}+\tfrac{44}{15}\pi^{4}G_{5}-\tfrac{40}{3}\pi^{2}G_{2}G_{5}G_{8}+8\pi^{2}G_{82}G_{5}G_{8}\nonumber\\
&\quad+8\pi^{2}G_{83}G_{5}G_{8}+8\pi^{2}G_{84}G_{5}G_{8}+8\pi^{2}G_{85}G_{5}G_{8}-32G_{5}G_{8}\zeta_{3}+\tfrac{44}{15}\pi^{4}G_{8}-\tfrac{4}{3}\pi^{2}G_{5}G_{11}\nonumber\\
&\quad-\tfrac{4}{3}\pi^{2}G_{8}G_{11}+4\pi^{2}G_{5}G_{94}+4\pi^{2}G_{8}G_{94}+4\pi^{2}G_{5}G_{98}-4\pi^{2}G_{8}G_{98}-4\pi^{2}G_{5}G_{102}\nonumber\\
&\quad+4\pi^{2}G_{8}G_{102}-4\pi^{2}G_{5}G_{106}-4\pi^{2}G_{8}G_{106}+16G_{8}G_{11}G_{13}-32\pi^{2}G_{8}G_{13}-16G_{8}G_{11}G_{15}\nonumber\\
&\quad+8G_{8}G_{94}G_{15}-8G_{8}G_{98}G_{15}+8G_{8}G_{102}G_{15}-8G_{8}G_{106}G_{15}+32\pi^{2}G_{8}G_{15}+16G_{8}G_{11}G_{17}\nonumber\\
&\quad-32\pi^{2}G_{8}G_{17}+16G_{5}G_{11}G_{18}-32\pi^{2}G_{5}G_{18}+16G_{82}G_{15}G_{19}-16G_{83}G_{15}G_{19}-16G_{84}G_{15}G_{19}\nonumber\\
&\quad+16G_{85}G_{15}G_{19}-16G_{5}G_{11}G_{19}+8G_{5}G_{94}G_{19}+8G_{5}G_{98}G_{19}-8G_{5}G_{102}G_{19}-8G_{5}G_{106}G_{19}\nonumber\\
&\quad+32\pi^{2}G_{5}G_{19}+16G_{5}G_{11}G_{20}-32\pi^{2}G_{5}G_{20}-32G_{5}G_{8}G_{24}-32G_{5}G_{8}G_{26}+16G_{5}G_{8}G_{119}\nonumber\\
&\quad+8\pi^{2}G_{119}+16G_{5}G_{8}G_{129}-8\pi^{2}G_{129}+16G_{5}G_{8}G_{139}-8\pi^{2}G_{139}+16G_{5}G_{8}G_{149}+8\pi^{2}G_{149}\nonumber\\
&\quad-24G_{94}G_{34}-24G_{98}G_{34}+24G_{102}G_{34}+24G_{106}G_{34}+48G_{18}G_{34}-48G_{19}G_{34}+48G_{20}G_{34}\nonumber\\
&\quad-4\pi^{2}G_{34}-24G_{94}G_{43}+24G_{98}G_{43}-24G_{102}G_{43}+24G_{106}G_{43}+48G_{13}G_{43}-48G_{15}G_{43}\nonumber\\
&\quad+48G_{17}G_{43}-4\pi^{2}G_{43}+24G_{5}G_{166}+24G_{8}G_{166}+24G_{5}G_{174}-24G_{8}G_{174}-24G_{5}G_{182}+24G_{8}G_{182}\nonumber\\
&\quad-24G_{5}G_{190}-24G_{8}G_{190}-288G_{8}G_{53}-32G_{8}G_{57}-48G_{82}G_{59}+48G_{83}G_{59}+48G_{84}G_{59}-48G_{85}G_{59}\nonumber\\
&\quad+320G_{8}G_{59}-32G_{8}G_{61}-288G_{8}G_{65}-288G_{5}G_{68}-32G_{5}G_{69}-48G_{82}G_{70}+48G_{83}G_{70}\nonumber\\
&\quad+48G_{84}G_{70}-48G_{85}G_{70}+320G_{5}G_{70}-32G_{5}G_{71}-288G_{5}G_{72}+48G_{207}-48G_{217}-48G_{227}+48G_{237}\label{app:B110}
\end{align}

\begin{align}
B_{210}&=\tfrac{1}{9}\pi^{4}G_{5}-4G_{5}G_{8}\zeta_{3}-\tfrac{1}{9}\pi^{4}G_{8}+\tfrac{4}{3}\pi^{2}G_{8}G_{13}-\tfrac{4}{3}\pi^{2}G_{8}G_{14}+\tfrac{8}{3}\pi^{2}G_{7}G_{15}\nonumber\\
&\quad-\tfrac{40}{3}\pi^{2}G_{8}G_{15}+\tfrac{8}{3}\pi^{2}G_{9}G_{15}+8G_{15}\zeta_{3}-\tfrac{4}{3}\pi^{2}G_{8}G_{16}+\tfrac{4}{3}\pi^{2}G_{8}G_{17}-\tfrac{4}{3}\pi^{2}G_{5}G_{18}\nonumber\\
&\quad+\tfrac{4}{3}\pi^{2}G_{5}G_{19}-\tfrac{4}{3}\pi^{2}G_{5}G_{20}+32G_{18}G_{31}-32G_{19}G_{31}+32G_{20}G_{31}-\tfrac{8}{3}\pi^{2}G_{31}+16G_{18}G_{33}\nonumber\\
&\quad-16G_{19}G_{33}+16G_{20}G_{33}-\tfrac{4}{3}\pi^{2}G_{33}-48G_{18}G_{34}+48G_{19}G_{34}-48G_{20}G_{34}+4\pi^{2}G_{34}+16G_{18}G_{35}\nonumber\\
&\quad-16G_{19}G_{35}+16G_{20}G_{35}-\tfrac{4}{3}\pi^{2}G_{35}+32G_{18}G_{37}-32G_{19}G_{37}+32G_{20}G_{37}-\tfrac{8}{3}\pi^{2}G_{37}\nonumber\\
&\quad-32G_{15}G_{39}+32G_{15}G_{40}-32G_{15}G_{41}+32G_{15}G_{42}-32G_{15}G_{43}+32G_{15}G_{44}-32G_{15}G_{45}\nonumber\\
&\quad+32G_{15}G_{46}-32G_{15}G_{47}-32G_{8}G_{51}-16G_{8}G_{52}+48G_{8}G_{53}-16G_{8}G_{54}-32G_{8}G_{55}\nonumber\\
&\quad+16G_{8}G_{56}+16G_{8}G_{57}+16G_{8}G_{58}-160G_{8}G_{59}+16G_{8}G_{60}+16G_{8}G_{61}+16G_{8}G_{62}\nonumber\\
&\quad-32G_{8}G_{63}-16G_{8}G_{64}+48G_{8}G_{65}-16G_{8}G_{66}-32G_{8}G_{67}\label{app:B210}
\end{align}

\begin{align}
B_{200}&=-\tfrac{44}{45}\pi^{4}G_{5}+\tfrac{4}{3}\pi^{2}G_{82}G_{5}G_{8}-\tfrac{4}{3}\pi^{2}G_{83}G_{5}G_{8}-\tfrac{4}{3}\pi^{2}G_{84}G_{5}G_{8}+\tfrac{4}{3}\pi^{2}G_{85}G_{5}G_{8}+\tfrac{4}{3}\pi^{2}G_{5}G_{11}\nonumber\\
&\quad+\tfrac{4}{3}\pi^{2}G_{5}G_{94}-\tfrac{4}{3}\pi^{2}G_{5}G_{98}+\tfrac{4}{3}\pi^{2}G_{5}G_{102}-\tfrac{4}{3}\pi^{2}G_{5}G_{106}+8\pi^{2}G_{2}G_{15}-\tfrac{16}{3}\pi^{2}G_{82}G_{15}\nonumber\\
&\quad-\tfrac{16}{3}\pi^{2}G_{83}G_{15}-\tfrac{16}{3}\pi^{2}G_{84}G_{15}-\tfrac{16}{3}\pi^{2}G_{85}G_{15}+\tfrac{8}{3}\pi^{2}G_{8}G_{15}+32G_{15}\zeta_{3}+8G_{5}G_{94}G_{19}\nonumber\\
&\quad-8G_{5}G_{98}G_{19}+8G_{5}G_{102}G_{19}-8G_{5}G_{106}G_{19}-\tfrac{4}{3}\pi^{2}G_{5}G_{19}+32G_{15}G_{24}-32G_{15}G_{25}+32G_{15}G_{26}\nonumber\\
&\quad+8G_{5}G_{8}G_{119}-8G_{5}G_{8}G_{129}-8G_{5}G_{8}G_{139}+8G_{5}G_{8}G_{149}-32G_{11}G_{31}+32G_{19}G_{31}\nonumber\\
&\quad+\tfrac{64}{3}\pi^{2}G_{31}-16G_{11}G_{33}+16G_{19}G_{33}+\tfrac{32}{3}\pi^{2}G_{33}-24G_{82}G_{8}G_{34}+24G_{83}G_{8}G_{34}+24G_{84}G_{8}G_{34}\nonumber\\
&\quad-24G_{85}G_{8}G_{34}+48G_{11}G_{34}-24G_{94}G_{34}+24G_{98}G_{34}-24G_{102}G_{34}+24G_{106}G_{34}-48G_{19}G_{34}\nonumber\\
&\quad-32\pi^{2}G_{34}-16G_{11}G_{35}+16G_{19}G_{35}+\tfrac{32}{3}\pi^{2}G_{35}-32G_{11}G_{37}+32G_{19}G_{37}+\tfrac{64}{3}\pi^{2}G_{37}\nonumber\\
&\quad-32G_{15}G_{42}+8G_{82}G_{5}G_{43}-8G_{83}G_{5}G_{43}-8G_{84}G_{5}G_{43}+8G_{85}G_{5}G_{43}+32G_{15}G_{43}\nonumber\\
&\quad-32G_{15}G_{44}+8G_{5}G_{166}-8G_{5}G_{174}+8G_{5}G_{182}-8G_{5}G_{190}+128G_{2}G_{59}-64G_{82}G_{59}\nonumber\\
&\quad-64G_{83}G_{59}-64G_{84}G_{59}-64G_{85}G_{59}+256G_{74}+64G_{76}-320G_{77}+64G_{78}+256G_{80}\label{app:B200}
\end{align}

\begin{align}
B_{111}&=-\tfrac{2}{9}\pi^{4}G_{2}-4G_{2}G_{5}\zeta_{3}+\tfrac{1}{9}\pi^{4}G_{5}-\tfrac{4}{3}\pi^{2}G_{2}G_{5}G_{7}+\tfrac{8}{3}\pi^{2}G_{1}G_{5}G_{8}-\tfrac{4}{3}\pi^{2}G_{2}G_{4}G_{8}\nonumber\\
&\quad+\tfrac{16}{3}\pi^{2}G_{2}G_{5}G_{8}-\tfrac{4}{3}\pi^{2}G_{2}G_{6}G_{8}-4G_{2}G_{8}\zeta_{3}+\tfrac{8}{3}\pi^{2}G_{3}G_{5}G_{8}+8G_{5}G_{8}\zeta_{3}+\tfrac{1}{9}\pi^{4}G_{8}\nonumber\\
&\quad-\tfrac{4}{3}\pi^{2}G_{2}G_{5}G_{9}-\tfrac{4}{3}\pi^{2}G_{5}G_{10}-\tfrac{4}{3}\pi^{2}G_{8}G_{10}+\tfrac{4}{3}\pi^{2}G_{5}G_{11}+\tfrac{4}{3}\pi^{2}G_{8}G_{11}-\tfrac{4}{3}\pi^{2}G_{5}G_{12}\nonumber\\
&\quad-\tfrac{4}{3}\pi^{2}G_{8}G_{12}+\tfrac{8}{3}\pi^{2}G_{2}G_{13}+16G_{8}G_{10}G_{13}-16G_{8}G_{11}G_{13}+16G_{8}G_{12}G_{13}-\tfrac{4}{3}\pi^{2}G_{8}G_{13}\nonumber\\
&\quad-\tfrac{8}{3}\pi^{2}G_{2}G_{15}-16G_{8}G_{10}G_{15}+16G_{8}G_{11}G_{15}-16G_{8}G_{12}G_{15}+\tfrac{4}{3}\pi^{2}G_{8}G_{15}+\tfrac{8}{3}\pi^{2}G_{2}G_{17}\nonumber\\
&\quad+16G_{8}G_{10}G_{17}-16G_{8}G_{11}G_{17}+16G_{8}G_{12}G_{17}-\tfrac{4}{3}\pi^{2}G_{8}G_{17}-32G_{2}G_{13}G_{18}+32G_{2}G_{15}G_{18}\nonumber\\
&\quad-32G_{2}G_{17}G_{18}+\tfrac{8}{3}\pi^{2}G_{2}G_{18}+16G_{5}G_{10}G_{18}-16G_{5}G_{11}G_{18}+16G_{5}G_{12}G_{18}-\tfrac{4}{3}\pi^{2}G_{5}G_{18}\nonumber\\
&\quad+32G_{2}G_{13}G_{19}-32G_{2}G_{15}G_{19}+32G_{2}G_{17}G_{19}-\tfrac{8}{3}\pi^{2}G_{2}G_{19}-16G_{5}G_{10}G_{19}+16G_{5}G_{11}G_{19}\nonumber\\
&\quad-16G_{5}G_{12}G_{19}+\tfrac{4}{3}\pi^{2}G_{5}G_{19}-32G_{2}G_{13}G_{20}+32G_{2}G_{15}G_{20}-32G_{2}G_{17}G_{20}+\tfrac{8}{3}\pi^{2}G_{2}G_{20}\nonumber\\
&\quad+16G_{5}G_{10}G_{20}-16G_{5}G_{11}G_{20}+16G_{5}G_{12}G_{20}-\tfrac{4}{3}\pi^{2}G_{5}G_{20}-32G_{5}G_{8}G_{21}+32G_{5}G_{8}G_{22}\nonumber\\
&\quad-32G_{5}G_{8}G_{23}+32G_{5}G_{8}G_{24}+32G_{5}G_{8}G_{26}-32G_{5}G_{8}G_{27}+32G_{5}G_{8}G_{28}-32G_{5}G_{8}G_{29}\nonumber\\
&\quad+16G_{2}G_{8}G_{30}-16G_{2}G_{8}G_{31}+16G_{2}G_{8}G_{32}-16G_{2}G_{8}G_{33}+16G_{2}G_{8}G_{34}-16G_{2}G_{8}G_{35}\nonumber\\
&\quad+16G_{2}G_{8}G_{36}-16G_{2}G_{8}G_{37}+16G_{2}G_{8}G_{38}+16G_{2}G_{5}G_{39}-16G_{2}G_{5}G_{40}+16G_{2}G_{5}G_{41}\nonumber\\
&\quad-16G_{2}G_{5}G_{42}+16G_{2}G_{5}G_{43}-16G_{2}G_{5}G_{44}+16G_{2}G_{5}G_{45}-16G_{2}G_{5}G_{46}+16G_{2}G_{5}G_{47}\label{app:B111}
\end{align}

\begin{align}
B_{101}&=-16G_{2}G_{5}\zeta_{3}+\tfrac{44}{45}\pi^{4}G_{5}-\tfrac{20}{3}\pi^{2}G_{2}G_{5}G_{8}+\tfrac{8}{3}\pi^{2}G_{2}G_{5}G_{86}+\tfrac{8}{3}\pi^{2}G_{2}G_{5}G_{87}+\tfrac{8}{3}\pi^{2}G_{2}G_{5}G_{88}\nonumber\\
&\quad+\tfrac{8}{3}\pi^{2}G_{2}G_{5}G_{89}-\tfrac{32}{3}\pi^{2}G_{5}G_{10}+\tfrac{32}{3}\pi^{2}G_{5}G_{11}-\tfrac{32}{3}\pi^{2}G_{5}G_{12}+16G_{86}G_{11}G_{15}-\tfrac{8}{3}\pi^{2}G_{86}G_{15}\nonumber\\
&\quad-16G_{87}G_{11}G_{15}+\tfrac{8}{3}\pi^{2}G_{87}G_{15}-16G_{88}G_{11}G_{15}+\tfrac{8}{3}\pi^{2}G_{88}G_{15}+16G_{89}G_{11}G_{15}-\tfrac{8}{3}\pi^{2}G_{89}G_{15}\nonumber\\
&\quad-32G_{2}G_{13}G_{19}+32G_{2}G_{15}G_{19}-32G_{2}G_{17}G_{19}+\tfrac{8}{3}\pi^{2}G_{2}G_{19}+16G_{5}G_{10}G_{19}-16G_{5}G_{11}G_{19}\nonumber\\
&\quad+16G_{5}G_{12}G_{19}-\tfrac{4}{3}\pi^{2}G_{5}G_{19}+8G_{5}G_{11}G_{110}-\tfrac{4}{3}\pi^{2}G_{5}G_{110}-8G_{5}G_{11}G_{111}+\tfrac{4}{3}\pi^{2}G_{5}G_{111}\nonumber\\
&\quad+8G_{5}G_{11}G_{112}-\tfrac{4}{3}\pi^{2}G_{5}G_{112}-8G_{5}G_{11}G_{113}+\tfrac{4}{3}\pi^{2}G_{5}G_{113}-32G_{5}G_{8}G_{25}+16G_{5}G_{86}G_{25}\nonumber\\
&\quad+16G_{5}G_{87}G_{25}+16G_{5}G_{88}G_{25}+16G_{5}G_{89}G_{25}-48G_{10}G_{34}+48G_{11}G_{34}-48G_{12}G_{34}-24G_{110}G_{34}\nonumber\\
&\quad+24G_{111}G_{34}-24G_{112}G_{34}+24G_{113}G_{34}+4\pi^{2}G_{34}+16G_{2}G_{5}G_{42}-16G_{2}G_{5}G_{43}+16G_{2}G_{5}G_{44}\nonumber\\
&\quad-16G_{15}G_{158}+16G_{15}G_{159}+16G_{15}G_{160}-16G_{15}G_{161}-64G_{5}G_{48}+64G_{5}G_{49}-64G_{5}G_{50}\nonumber\\
&\quad+96G_{2}G_{53}+32G_{2}G_{57}-128G_{2}G_{59}-32G_{86}G_{59}+32G_{87}G_{59}+32G_{88}G_{59}-32G_{89}G_{59}\nonumber\\
&\quad+32G_{2}G_{61}+96G_{2}G_{65}-8G_{5}G_{198}+8G_{5}G_{199}-8G_{5}G_{200}+8G_{5}G_{201}\label{app:B101}
\end{align}
\endgroup

\clearpage
\subsection{Tables of harmonic and Goncharov polylogarithms}
\label{app:table}
The 245 functions used in the coefficient blocks of both tripoles are defined below. The first table contains 81 single-variable HPLs in the GPL kernel convention; the second contains 164 GPLs with variable-dependent letters. We use
\begin{equation}
 G(a_1,\ldots,a_n;t)=\int_0^t\frac{\dd t'}{t'-a_1}G(a_2,\ldots,a_n;t'),\qquad
 G(;t)=1,\qquad G(\underbrace{0,\ldots,0}_{n};t)=\frac{\ln^n t}{n!}.
\end{equation}
For the usual HPL convention $G(a_1,\ldots,a_n;t)=(-1)^{\#\{j:a_j=1\}}H_{a_1,\ldots,a_n}(t)$ when $a_j\in\{0,\pm1\}$. We work on the branch $0<y,z,k<1$; for a permuted block, permute all arguments and letters. Only the HPL table is needed for Eqs.~(\ref{v39:supp:indexA100})--(\ref{v39:A210}).
\begin{center}
\normalsize
\textbf{HPL table: $G_1$--$G_{81}$}\par\smallskip
\setlength{\tabcolsep}{3pt}
\renewcommand{\arraystretch}{1.45}
\begin{tabular*}{\textwidth}{@{\extracolsep{\fill}}r l r l r l@{}}
\toprule
$i$ & $G_i$ & $i$ & $G_i$ & $i$ & $G_i$ \\
\midrule
1 & $G(-1;k)$ & 28 & $G(1,0,0;k)$ & 55 & $G(-1,1,0,0;y)$ \\
2 & $G(0;k)$ & 29 & $G(1,1,0;k)$ & 56 & $G(0,-1,-1,0;y)$ \\
3 & $G(1;k)$ & 30 & $G(-1,-1,0;y)$ & 57 & $G(0,-1,0,0;y)$ \\
4 & $G(-1;y)$ & 31 & $G(-1,0,0;y)$ & 58 & $G(0,-1,1,0;y)$ \\
5 & $G(0;y)$ & 32 & $G(-1,1,0;y)$ & 59 & $G(0,0,0,0;y)$ \\
6 & $G(1;y)$ & 33 & $G(0,-1,0;y)$ & 60 & $G(0,1,-1,0;y)$ \\
7 & $G(-1;z)$ & 34 & $G(0,0,0;y)$ & 61 & $G(0,1,0,0;y)$ \\
8 & $G(0;z)$ & 35 & $G(0,1,0;y)$ & 62 & $G(0,1,1,0;y)$ \\
9 & $G(1;z)$ & 36 & $G(1,-1,0;y)$ & 63 & $G(1,-1,0,0;y)$ \\
10 & $G(-1,0;k)$ & 37 & $G(1,0,0;y)$ & 64 & $G(1,0,-1,0;y)$ \\
11 & $G(0,0;k)$ & 38 & $G(1,1,0;y)$ & 65 & $G(1,0,0,0;y)$ \\
12 & $G(1,0;k)$ & 39 & $G(-1,-1,0;z)$ & 66 & $G(1,0,1,0;y)$ \\
13 & $G(-1,0;y)$ & 40 & $G(-1,0,0;z)$ & 67 & $G(1,1,0,0;y)$ \\
14 & $G(0,-1;y)$ & 41 & $G(-1,1,0;z)$ & 68 & $G(-1,0,0,0;z)$ \\
15 & $G(0,0;y)$ & 42 & $G(0,-1,0;z)$ & 69 & $G(0,-1,0,0;z)$ \\
16 & $G(0,1;y)$ & 43 & $G(0,0,0;z)$ & 70 & $G(0,0,0,0;z)$ \\
17 & $G(1,0;y)$ & 44 & $G(0,1,0;z)$ & 71 & $G(0,1,0,0;z)$ \\
18 & $G(-1,0;z)$ & 45 & $G(1,-1,0;z)$ & 72 & $G(1,0,0,0;z)$ \\
19 & $G(0,0;z)$ & 46 & $G(1,0,0;z)$ & 73 & $G(-1,-1,0,0,0;y)$ \\
20 & $G(1,0;z)$ & 47 & $G(1,1,0;z)$ & 74 & $G(-1,0,0,0,0;y)$ \\
21 & $G(-1,-1,0;k)$ & 48 & $G(-1,0,0,0;k)$ & 75 & $G(-1,1,0,0,0;y)$ \\
22 & $G(-1,0,0;k)$ & 49 & $G(0,0,0,0;k)$ & 76 & $G(0,-1,0,0,0;y)$ \\
23 & $G(-1,1,0;k)$ & 50 & $G(1,0,0,0;k)$ & 77 & $G(0,0,0,0,0;y)$ \\
24 & $G(0,-1,0;k)$ & 51 & $G(-1,-1,0,0;y)$ & 78 & $G(0,1,0,0,0;y)$ \\
25 & $G(0,0,0;k)$ & 52 & $G(-1,0,-1,0;y)$ & 79 & $G(1,-1,0,0,0;y)$ \\
26 & $G(0,1,0;k)$ & 53 & $G(-1,0,0,0;y)$ & 80 & $G(1,0,0,0,0;y)$ \\
27 & $G(1,-1,0;k)$ & 54 & $G(-1,0,1,0;y)$ & 81 & $G(1,1,0,0,0;y)$ \\
\bottomrule
\end{tabular*}
\end{center}
\clearpage
\begin{center}
\normalsize
\textbf{GPL table: $G_{82}$--$G_{164}$}\par\smallskip
\setlength{\tabcolsep}{3pt}
\renewcommand{\arraystretch}{1.75}
\begin{tabular*}{\textwidth}{@{\extracolsep{\fill}}r l r l r l@{}}
\toprule
$i$ & $G_i$ & $i$ & $G_i$ & $i$ & $G_i$ \\
\midrule
82 & $G(-1/(yz);k)$ & 110 & $G(-1/(ky),0;z)$ & 138 & $G(-z/y,-1,0;k)$ \\
83 & $G(-y/z;k)$ & 111 & $G(-k/y,0;z)$ & 139 & $G(-z/y,0,0;k)$ \\
84 & $G(-z/y;k)$ & 112 & $G(-y/k,0;z)$ & 140 & $G(-z/y,0,-1/(yz);k)$ \\
85 & $G(-yz;k)$ & 113 & $G(-ky,0;z)$ & 141 & $G(-z/y,0,-y/z;k)$ \\
86 & $G(-1/(ky);z)$ & 114 & $G(0,-1/(yz),0;k)$ & 142 & $G(-z/y,0,-z/y;k)$ \\
87 & $G(-k/y;z)$ & 115 & $G(0,-y/z,0;k)$ & 143 & $G(-z/y,0,-yz;k)$ \\
88 & $G(-y/k;z)$ & 116 & $G(0,-z/y,0;k)$ & 144 & $G(-z/y,1,0;k)$ \\
89 & $G(-ky;z)$ & 117 & $G(0,-yz,0;k)$ & 145 & $G(-z/y,-1/(yz),0;k)$ \\
90 & $G(0,-1/(yz);k)$ & 118 & $G(-1/(yz),-1,0;k)$ & 146 & $G(-z/y,-y/z,0;k)$ \\
91 & $G(0,-y/z;k)$ & 119 & $G(-1/(yz),0,0;k)$ & 147 & $G(-z/y,-yz,0;k)$ \\
92 & $G(0,-z/y;k)$ & 120 & $G(-1/(yz),0,-1/(yz);k)$ & 148 & $G(-yz,-1,0;k)$ \\
93 & $G(0,-yz;k)$ & 121 & $G(-1/(yz),0,-y/z;k)$ & 149 & $G(-yz,0,0;k)$ \\
94 & $G(-1/(yz),0;k)$ & 122 & $G(-1/(yz),0,-z/y;k)$ & 150 & $G(-yz,0,-1/(yz);k)$ \\
95 & $G(-1/(yz),-y/z;k)$ & 123 & $G(-1/(yz),0,-yz;k)$ & 151 & $G(-yz,0,-y/z;k)$ \\
96 & $G(-1/(yz),-z/y;k)$ & 124 & $G(-1/(yz),1,0;k)$ & 152 & $G(-yz,0,-z/y;k)$ \\
97 & $G(-1/(yz),-yz;k)$ & 125 & $G(-1/(yz),-y/z,0;k)$ & 153 & $G(-yz,0,-yz;k)$ \\
98 & $G(-y/z,0;k)$ & 126 & $G(-1/(yz),-z/y,0;k)$ & 154 & $G(-yz,1,0;k)$ \\
99 & $G(-y/z,-1/(yz);k)$ & 127 & $G(-1/(yz),-yz,0;k)$ & 155 & $G(-yz,-1/(yz),0;k)$ \\
100 & $G(-y/z,-z/y;k)$ & 128 & $G(-y/z,-1,0;k)$ & 156 & $G(-yz,-y/z,0;k)$ \\
101 & $G(-y/z,-yz;k)$ & 129 & $G(-y/z,0,0;k)$ & 157 & $G(-yz,-z/y,0;k)$ \\
102 & $G(-z/y,0;k)$ & 130 & $G(-y/z,0,-1/(yz);k)$ & 158 & $G(-1/(ky),0,0;z)$ \\
103 & $G(-z/y,-1/(yz);k)$ & 131 & $G(-y/z,0,-y/z;k)$ & 159 & $G(-k/y,0,0;z)$ \\
104 & $G(-z/y,-y/z;k)$ & 132 & $G(-y/z,0,-z/y;k)$ & 160 & $G(-y/k,0,0;z)$ \\
105 & $G(-z/y,-yz;k)$ & 133 & $G(-y/z,0,-yz;k)$ & 161 & $G(-ky,0,0;z)$ \\
106 & $G(-yz,0;k)$ & 134 & $G(-y/z,1,0;k)$ & 162 & $G(0,-1/(yz),0,0;k)$ \\
107 & $G(-yz,-1/(yz);k)$ & 135 & $G(-y/z,-1/(yz),0;k)$ & 163 & $G(0,-y/z,0,0;k)$ \\
108 & $G(-yz,-y/z;k)$ & 136 & $G(-y/z,-z/y,0;k)$ & 164 & $G(0,-z/y,0,0;k)$ \\
109 & $G(-yz,-z/y;k)$ & 137 & $G(-y/z,-yz,0;k)$ &  &  \\
\bottomrule
\end{tabular*}
\end{center}
\clearpage
\begin{center}
\normalsize
\textbf{GPL table (continued): $G_{165}$--$G_{245}$}\par\smallskip
\setlength{\tabcolsep}{3pt}
\renewcommand{\arraystretch}{1.8}
\begin{tabular*}{\textwidth}{@{\extracolsep{\fill}}r l r l r l@{}}
\toprule
$i$ & $G_i$ & $i$ & $G_i$ & $i$ & $G_i$ \\
\midrule
165 & $G(0,-yz,0,0;k)$ & 192 & $G(-yz,0,-y/z,0;k)$ & 219 & $G(-y/z,0,-y/z,0,0;k)$ \\
166 & $G(-1/(yz),0,0,0;k)$ & 193 & $G(-yz,0,-z/y,0;k)$ & 220 & $G(-y/z,0,-z/y,0,0;k)$ \\
167 & $G(-1/(yz),0,-1/(yz),0;k)$ & 194 & $G(-yz,0,-yz,0;k)$ & 221 & $G(-y/z,0,-yz,0,0;k)$ \\
168 & $G(-1/(yz),0,-y/z,0;k)$ & 195 & $G(-yz,-1/(yz),0,0;k)$ & 222 & $G(-y/z,1,0,0,0;k)$ \\
169 & $G(-1/(yz),0,-z/y,0;k)$ & 196 & $G(-yz,-y/z,0,0;k)$ & 223 & $G(-y/z,-1/(yz),0,0,0;k)$ \\
170 & $G(-1/(yz),0,-yz,0;k)$ & 197 & $G(-yz,-z/y,0,0;k)$ & 224 & $G(-y/z,-z/y,0,0,0;k)$ \\
171 & $G(-1/(yz),-y/z,0,0;k)$ & 198 & $G(-1/(ky),0,0,0;z)$ & 225 & $G(-y/z,-yz,0,0,0;k)$ \\
172 & $G(-1/(yz),-z/y,0,0;k)$ & 199 & $G(-k/y,0,0,0;z)$ & 226 & $G(-z/y,-1,0,0,0;k)$ \\
173 & $G(-1/(yz),-yz,0,0;k)$ & 200 & $G(-y/k,0,0,0;z)$ & 227 & $G(-z/y,0,0,0,0;k)$ \\
174 & $G(-y/z,0,0,0;k)$ & 201 & $G(-ky,0,0,0;z)$ & 228 & $G(-z/y,0,-1/(yz),0,0;k)$ \\
175 & $G(-y/z,0,-1/(yz),0;k)$ & 202 & $G(0,-1/(yz),0,0,0;k)$ & 229 & $G(-z/y,0,-y/z,0,0;k)$ \\
176 & $G(-y/z,0,-y/z,0;k)$ & 203 & $G(0,-y/z,0,0,0;k)$ & 230 & $G(-z/y,0,-z/y,0,0;k)$ \\
177 & $G(-y/z,0,-z/y,0;k)$ & 204 & $G(0,-z/y,0,0,0;k)$ & 231 & $G(-z/y,0,-yz,0,0;k)$ \\
178 & $G(-y/z,0,-yz,0;k)$ & 205 & $G(0,-yz,0,0,0;k)$ & 232 & $G(-z/y,1,0,0,0;k)$ \\
179 & $G(-y/z,-1/(yz),0,0;k)$ & 206 & $G(-1/(yz),-1,0,0,0;k)$ & 233 & $G(-z/y,-1/(yz),0,0,0;k)$ \\
180 & $G(-y/z,-z/y,0,0;k)$ & 207 & $G(-1/(yz),0,0,0,0;k)$ & 234 & $G(-z/y,-y/z,0,0,0;k)$ \\
181 & $G(-y/z,-yz,0,0;k)$ & 208 & $G(-1/(yz),0,-1/(yz),0,0;k)$ & 235 & $G(-z/y,-yz,0,0,0;k)$ \\
182 & $G(-z/y,0,0,0;k)$ & 209 & $G(-1/(yz),0,-y/z,0,0;k)$ & 236 & $G(-yz,-1,0,0,0;k)$ \\
183 & $G(-z/y,0,-1/(yz),0;k)$ & 210 & $G(-1/(yz),0,-z/y,0,0;k)$ & 237 & $G(-yz,0,0,0,0;k)$ \\
184 & $G(-z/y,0,-y/z,0;k)$ & 211 & $G(-1/(yz),0,-yz,0,0;k)$ & 238 & $G(-yz,0,-1/(yz),0,0;k)$ \\
185 & $G(-z/y,0,-z/y,0;k)$ & 212 & $G(-1/(yz),1,0,0,0;k)$ & 239 & $G(-yz,0,-y/z,0,0;k)$ \\
186 & $G(-z/y,0,-yz,0;k)$ & 213 & $G(-1/(yz),-y/z,0,0,0;k)$ & 240 & $G(-yz,0,-z/y,0,0;k)$ \\
187 & $G(-z/y,-1/(yz),0,0;k)$ & 214 & $G(-1/(yz),-z/y,0,0,0;k)$ & 241 & $G(-yz,0,-yz,0,0;k)$ \\
188 & $G(-z/y,-y/z,0,0;k)$ & 215 & $G(-1/(yz),-yz,0,0,0;k)$ & 242 & $G(-yz,1,0,0,0;k)$ \\
189 & $G(-z/y,-yz,0,0;k)$ & 216 & $G(-y/z,-1,0,0,0;k)$ & 243 & $G(-yz,-1/(yz),0,0,0;k)$ \\
190 & $G(-yz,0,0,0;k)$ & 217 & $G(-y/z,0,0,0,0;k)$ & 244 & $G(-yz,-y/z,0,0,0;k)$ \\
191 & $G(-yz,0,-1/(yz),0;k)$ & 218 & $G(-y/z,0,-1/(yz),0,0;k)$ & 245 & $G(-yz,-z/y,0,0,0;k)$ \\
\bottomrule
\end{tabular*}
\end{center}

\clearpage
\setlength{\abovedisplayskip}{6pt plus 2pt minus 3pt}
\setlength{\belowdisplayskip}{6pt plus 2pt minus 3pt}
\section{Single-cusp representation of \texorpdfstring{$F_1$}{F1}}
\label{supp:conventions}
The two single-cusp quantities entering the reconstruction formula~(\ref{recon}) are
\begin{align}
 G&=8a_s^2g_2+a_s^3N_cg_4+\ord(a_s^4),
 \label{v39:lightP}\\
 C&=g_1+a_sN_c\left(\frac{g_{3,2}}{8}-2\zeta_3\right)+\ord(a_s^2),
 \label{v39:normalizedcusp}
\end{align}
where the second line follows from the two-loop generalized cusp~\cite{CHMS,HH,GHKM}. For the four functions below, set $t=x_{ij}$, $\xi=\xi_{ij}$, and evaluate the entries $G_i$ of the HPL table in Sec.~\ref{app:table} at $y=t$, so that $\ell=G_5=\ln t$. We use the notation of the companion \emph{Letter}~\cite{partII}, with $r(t)$ replaced by $-\xi$,
\begin{align}
 g_1={}&-\xi\ell,\qquad
 g_2=(1-\xi)(\ell^2+\pi^2/6)+2\xi(G_{13}+G_{17}),\nonumber\\
 g_{3,2}={}&32\xi^2(G_{33}+G_{35})
 +\frac83\xi(1-\xi)\ell(2\ell^2+\pi^2)+16(1-\xi^2)\zeta_3,
 \label{supp:bracketfunctions}\\
 g_4={}&8\xi^2(\pi^2\ell+4\zeta_3)(G_4+G_6)
 -\frac83\xi(\xi+4)\pi^2(G_{13}+G_{17})
 -80\xi(1-\xi)\ell(G_{33}+G_{35})\nonumber\\
 &+32\xi(2\xi-1)(G_{53}+G_{65})
 +32\xi(5-2\xi)(G_{57}+G_{61})\nonumber\\
 &-64\xi^2(G_{52}+G_{54}+G_{64}+G_{66})
 -96\xi^2(G_{56}+G_{58}+G_{60}+G_{62})\nonumber\\
 &+(1-\xi)\Big[8\xi\zeta_3\ell-4(2-\xi)\pi^2\ell^2
 -\frac83(1-2\xi)\ell^4-\frac{65-7\xi}{45}\pi^4\Big].
 \label{supp:classical}
\end{align}
At fixed scalar product, $g_2$, $g_{3,2}$ and $g_4$ vanish as $t\to0$, while $g_1\sim-\ln t$. The constant $-2\zeta_3$ in Eq.~(\ref{v39:normalizedcusp}) drops out of the antisymmetric bracket. Expanding Eq.~(\ref{recon}) gives
\begin{align}
 F_1={}&8a_s^2[g_2,g_1]+a_s^3N_c\big([g_4,g_1]+[g_2,g_{3,2}]\big)+\ord(a_s^4).
 \label{v39:susybracket}
\end{align}
The last bracket is the term recovered from the two-loop normalized cusp. Collecting powers of $\xi_{ij}$ reproduces the four independent $A_{abc}$ in Sec.~\ref{app:antisymmetric}.

\end{document}